\documentclass[usenatbib]{mnras}

\usepackage{newtxtext,newtxmath}
\usepackage[T1]{fontenc}
\usepackage{graphicx}  
\usepackage{amsmath}  
\usepackage{float}
\usepackage[dvipsnames]{xcolor}
\usepackage{hyperref}
\usepackage{orcidlink}
\usepackage[most]{tcolorbox}
\usepackage{subcaption}
\usepackage{enumitem}
\usepackage{cuted}

\newtcolorbox{caveat}{colback=red!5!bg,colframe=orange!75!black,boxrule=0.45mm,coltext=fg}
\newtcolorbox{note}{colback=blue!10!white,colframe=blue!75!black,boxrule=0.45mm,coltext=black, sharp corners=downhill}
\newtcolorbox{highlight}{colback=yellow!10!white,colframe=yellow!75!black,boxrule=0.45mm,coltext=black, sharp corners=downhill,top=0mm,bottom=0mm,left=1mm,right=1mm}
\newtcolorbox{warning}[1][]{
  colback=yellow!5!white,
  colframe=yellow!75!black,
  top=4mm,
  fonttitle=\bfseries,
  colbacktitle=yellow!75!black,enhanced,
  attach boxed title to top left={yshift=-4mm, xshift=2mm},
  title={\faExclamationTriangle\quad}, 
  #1
}
\newtcolorbox{swarning}{ 
  colback=yellow!20!white,
  colframe=yellow!80!black,
  coltext=black,
  sharp corners=west,
  fonttitle=\bfseries,
  boxrule=0.5mm,
  leftrule=6mm,
  toprule=0pt,
  bottomrule=0pt,
  enhanced,
  overlay={
    \node[anchor=center, text=white, inner sep=1pt, circle] at ([xshift=3mm]frame.west) {\bfseries\LARGE !};
  }
}

\newcommand{\MSUN}{\rm M_{\odot}}

\newcommand{\RTWOC}{R_{\rm 200c}}

\newcommand{\cc}{\rm cm^{-3}}
\newcommand{\nh}{n_{\rm H}}
\newcommand{\cs}{c_{\rm s}}

\newcommand{\svt}{\sigma_{v,\rm{Turb}}}

\title[Resolved SNe and the multiphase ISM with VESTRAL]{
    Following the blast: the impact of resolved supernovae on the ISM of high-redshift galaxies in the VESTRAL simulations
}

\author[B. Saha et al.]{Bipradeep Saha \orcidlink{0000-0002-2329-7340},$^{1,2}$\thanks{E-mail: bisaha@mpia.de}
  Annalisa Pillepich\orcidlink{0000-0003-1065-927},$^{1}$
  Matthew C. Smith\orcidlink{0000-0002-9849-877X}$^3$,
  Dylan Nelson\orcidlink{0000-0001-8421-5890}$^{4, 5}$
  \newauthor
  Ravishankar Anirudh$^{1,2}$\orcidlink{0000-0002-3071-3365},
  Akanksha Kapahtia$^{1}$ \orcidlink{0000-0003-0348-0065}
  Simon C. O. Glover$^{4}$,
  and Ralf S. Klessen$^{4, 5}$\orcidlink{0000-0002-0560-3172}
  \\
  $^1$Max-Planck-Institut f{\"u}r Astronomie, K{\"o}nigstuhl 17, D-69117 Heidelberg, Germany\\
  $^2$Fakult\"at f\"ur Physik und Astronomie, Universit\"at Heidelberg, Im Neuenheimer Feld 226, 69120 Heidelberg, Germany\\
  $^3$Max-Planck-Institut f\"{u}r Astrophysik, Karl-Schwarzschild-Str. 1, 85741 Garching, Germany\\
  $^4$Universit\"at Heidelberg, Zentrum f\"ur Astronomie, ITA, Albert-Ueberle-Str. 2, D-69120 Heidelberg, Germany\\
  $^5$Universit\"at Heidelberg, Interdisziplin\"ares Zentrum f\"ur Wissenschaftliches Rechnen, INF 205, 69120 Heidelberg, Germany\\
}

\date{}
\pubyear{\the\year{}}

\begin{document}
\label{firstpage}
\pagerange{\pageref{firstpage}-\pageref{lastpage}}
\maketitle

\begin{abstract}
Supernovae (SNe) are expected to be a primary driver of the thermodynamics of the interstellar medium (ISM), yet how they shape the multiphase ISM of the first galaxies is largely unconstrained. We address this with VESTRAL, star-by-star cosmological zoom-in simulations of low-mass galaxies at $z > 5.5$, with $\sim3\,\MSUN$ baryonic mass resolution. At this resolution, $87-100$ per cent of SNe have a well-resolved Sedov-Taylor phase, and more than half explode in diffuse gas. With Lagrangian tracers, we follow the gas initially within 50 pc of SNe. Around the first SN of each galaxy, in a still pristine ISM at $z=8-17$, a hot phase ($T > 10^{4.5}$\,K) appears within a few Myr: it holds only a few per cent of the mass of this tracked gas, but most of its energy, and moves $5-10$ times faster than the cool gas. The cool and warm outflowing gas is always heated to at least $\sim10^4$\,K, while at later times about half of it has been through a hot phase and cooled again. Stacking the gas around many SN clusters across cosmic time, we find that  dense gas is dispersed into a warm-hot phase that then cools within a few Myr, whereas diffuse hot gas evolves slowly over tens of Myr and settles in the $\sim10^4$\,K warm phase until it is re-compressed and cools. Galaxy-wide, the velocity dispersions of cold, warm and hot gas peak before, during and $\sim10$\,Myr after SN bursts, respectively. SNe thus shape not only the thermal state but also the motions of the ISM of the first galaxies, with implications for their observed velocity dispersions and bursty star formation.
\end{abstract}

\begin{keywords}
galaxies: high-redshift - galaxies: ISM - galaxies: dwarf - ISM: supernova remnants - ISM: kinematics and dynamics - methods: numerical
\end{keywords}


\section{Introduction}

Supernova (SN) explosions in the first billion years ($z \gtrsim 5.5$) play a central role in shaping early galaxies as they assemble, regulating their star formation efficiency, chemical enrichment, and multiphase gas structure \citep{DekelSilk1986,MacLowFerrara1999,SomervilleDave2015,NaabOstriker2017,DayalFerrara2018}. In low-mass haloes with shallow gravitational potential wells, feedback from massive stars is expected to govern the baryon cycle. While stellar ionizing radiation heats surrounding birth clouds only to warm temperatures ($T \sim 10^4$ K), core-collapse SNe shock-heat interstellar gas to $T \gtrsim 10^6$ K. SNe are therefore expected to be a primary driver of the thermodynamics of the interstellar medium (ISM), setting its hot phase and multiphase structure \citep{McKeeOstriker1977}, as well as launching outflows. They are also expected to contribute to ISM turbulence, alongside cosmic gas accretion and gravitational instabilities, whose relative importance remains debated \citep[e.g.][]{ElmegreenScalo2004,KlessenGlover2016,Krumholz2018}. Together, these processes redistribute mass, momentum, energy, and metals between the ISM, circumgalactic medium (CGM), and intergalactic medium \citep[IGM;][]{SomervilleDave2015,Tumlinson2017,NaabOstriker2017}. However, the precise details of how parsec-scale SN blast waves couple across thermodynamic phases to launch galaxy-scale multiphase outflows remain an open problem, and how this unfolds in the first billion years is still largely unconstrained by observations.

At high redshift, the effects of SN feedback have so far been characterised largely through their galaxy-scale outcome: the large-scale outflows. Rest-frame optical spectroscopy with \textit{JWST} detects ionized outflows, seen as broad H$\alpha$ and [\ion{O}{iii}] components, in a substantial fraction of galaxies down to $M_\star \sim 10^{7}\,\MSUN$ at $z \sim 3 - 9$ \citep{Carniani2024,Cooper2025,Xu2025}. Combined ALMA and JWST observations have extended multiphase wind constraints directly into the Epoch of Reionization, revealing spatially resolved, SN-driven winds whose energetics match the galaxy's SN mechanical energy injection rate \citep{Parlanti2025,Davies2026}. Cosmological simulations of galaxies likewise quantify the impact of SNe mostly through mass, energy and metal fluxes across fixed galactocentric shells \citep[e.g.][]{Muratov2015,Nelson_2019_TNG50,Pandya2021,McClymont2025,Mitchell2020}. 
This contrasts with the local Universe, where the imprint of SNe on the ISM is observed directly, from individual remnants and superbubbles in the Milky Way and the Magellanic Clouds to the populations of feedback-driven bubbles mapped across nearby galaxies by PHANGS \citep[e.g.][]{Barnes_2023, Watkins2023_energetics}, and where stratified ISM tall-box simulations can study how SNe heat and stir the ISM \citep[e.g.][]{girichidis_2016,kim_2018}. At high redshift, instead, the ISM-scale imprint of SNe is accessible only indirectly.

Galactic winds themselves are observed to be multiphase, with cool and cold gas components together with ionized material as well as hot X-ray emitting components \citep{veilleux_galactic_2005}. Observations also show that low-mass galaxies at these epochs have high ionized-gas velocity dispersions \citep{Danhaive2025,SaldanaLopez2025}, and outflows may be preferentially associated with galaxies that have recently undergone a burst of star formation \citep{SaldanaLopez2025}. Star formation in these low-mass galaxies is bursty \citep{Endsley2024}, and some appear to be in a temporary quiescent (``mini-quenched'') phase shortly after a burst \citep{Looser2024}; see \citet{DaviesBelli2026} for a review. A natural interpretation, which we explore in this paper, is that SN feedback during these bursts links the three: it drives the outflows, raises the gas velocity dispersion and temporarily halts star formation. However, testing this interpretation directly with observations is challenging.
Rest-frame optical emission lines at high redshift probe predominantly warm ionized gas ($T \sim 10^4$ K), and we cannot probe the lower density hot gas ($T \gtrsim 10^6$ K) that may carry a large fraction of outflow energy. At the same time, spatially integrated spectra may blend coherent bulk outflows with small-scale internal ISM motions. Most fundamentally, observations provide instantaneous measurements, making simulations essential tools to follow the Lagrangian thermodynamical histories of gas.

Theoretically, the efficiency with which SNe heat and accelerate the ISM depends on how individual remnants evolve and cluster in space and time. In a uniform medium, a classical SN remnant evolves through four stages \citep[e.g.][]{Taylor1950,Sedov1959,Cioffi1988,Blondin1998,Draine2011}: (i) a ballistic \emph{free-expansion} phase, persisting until the swept-up ambient mass rivals the SN ejecta mass; (ii) an adiabatic, energy-conserving \emph{Sedov-Taylor} (ST) phase, during which the high thermal pressure of the shock-heated interior ($T \gtrsim 10^6$ K) drives blast-wave expansion and converts thermal energy into kinetic energy, substantially boosting radial momentum; (iii) a \emph{pressure-driven snowplough} phase, initiated at the shell-formation radius ($r_{\rm shell}$) once post-shock radiative cooling forms a thin, dense shell that continues to be pushed by residual interior thermal pressure; and (iv) a \emph{momentum-conserving snowplough} phase, once interior thermal support subsides and the cooled shell coasts into the ambient ISM. Because $r_{\rm shell}$ shrinks rapidly with increasing ambient density, an isolated SN detonating in dense star-forming gas exits its ST phase early and radiates away most of its thermal energy before imparting its full terminal momentum \citep{kim_2015,martizzi_2015}. Conversely, when pre-SN ionizing radiation and stellar winds clear dense birth clouds \citep{Rathjen2021,smith_2021} and multiple SNe cluster, subsequent explosions detonate inside hot, low-density cavities carved by earlier remnants, suppressing radiative losses and powering superbubble breakout \citep{sharma_hot_2014,girichidis_2016,gentry_2017,Kim2017,yadav_how_2017,fielding_2018}.

Capturing the interaction between hot expanding bubbles and a clumpy, multiphase ISM is hydrodynamically complex and requires high spatial and mass resolution. High-resolution stratified ISM-patch and isolated dwarf-galaxy simulations show that SN-driven winds develop a clear structure: tenuous hot gas ($T > 10^{4.5}$ K) carries the majority of the energy and metals at high velocities, whereas cooler phases ($T < 10^{4.5}$ K) move more slowly but dominate the outflowing mass \citep[e.g.][]{Li2017,kim_2018,kim_first_2020,fielding_structure_2022,Rathjen2023,steinwandel_structure_2024}. This has motivated subgrid wind frameworks such as \textsc{Arkenstone} \citep{smith_arkenstone_2024}. Whether, and how, similar gas structure emerges around SNe in cosmological galaxy simulations remains less clear.

Connecting this parsec-scale physics to early galaxy populations in a full cosmological setting is challenging. In particular, resolving $r_{\rm shell}$ across star-forming gas densities is generally prohibitive, necessitating subgrid prescriptions to mitigate the effects of numerical overcooling \citep[e.g.][]{DallaVecchiaSchaye_2012,kim_2015,Pillepich2018,smith_2018,Hopkins2018}. Discretizing stellar populations into massive single stellar population (SSP) particles further introduces artificial SN clustering and distorts local feedback timing \citep{Applebaum2020,smith_2021_sensitivity}. Star-by-star models eliminate these artefacts by sampling individual massive stars and coupling pre-SN feedback to discrete explosions \citep[e.g.][]{Hu2017,Emerick2019,smith_2021,andersson_2023,smith_2026}, but in cosmological volumes their computational expense has largely restricted them to faint dwarfs at $z=0$ or very low-mass minihaloes \citep[e.g.][]{Calura2022,Gutcke2022,Andersson2025,Brauer2025,brown_lyra_2026}. Furthermore, fluxes across fixed galactocentric shells and instantaneous phase diagrams record where gas sits at each time, but  cannot reconstruct the thermodynamical history of individual fluid elements. This requires Lagrangian tracers \citep[e.g.][]{Nelson_2013,Nelson_2015,Mitchell2020,Moseley2026}. 

In this paper, we address both challenges by investigating the Lagrangian evolution of SN-affected gas across the first billion years ($z \approx 20 \rightarrow 5.5$) using the VESTRAL cosmological zoom-in simulation suite \citep{Nelson2027a}, built on the star-by-star \textsc{Imladris} galaxy formation model \citep{smith_2026}. VESTRAL reaches  $\sim 3\,\MSUN$ baryonic mass resolution and sub-parsec ISM cell sizes in haloes up to $M_{\rm halo} \sim 10^{10}\,\MSUN$ ($M_\star$ up to $\sim 10^{9}\,\MSUN$), a regime in which the ST phase of individual SNe is expected to be directly resolved. We use Monte Carlo tracer particles \citep{genel_2013,Nelson_2013} to follow gas initially near SN sites across time. This lets us ask where SNe explode in early galaxies and how often their ST phase is resolved, how SN mass and energy are shared across gas phases, and to study the origin of cool gas outflows. We then connect these local flows to galaxy-wide gas masses and velocity dispersions, to study how SN bursts reshape the gas phases of early galaxies as a whole. 

This study forms part of the initial VESTRAL series \citep{Nelson2027a} and complements the Eulerian analysis of \citet{Smith2027}, which quantifies how SN-driven outflows operate on galactic and halo scales: here, we focus instead on how SN energy couples to the surrounding ISM, where these outflows originate.

The rest of this paper is organised as follows. Section~\ref{sec:methods} describes the VESTRAL simulations, their SN feedback implementation and our Lagrangian tracer methodology. In Section~\ref{sec:results}, we proceed from individual SNe to whole galaxies. We first characterise where and when SNe explode, how clustered they are, and how well their Sedov-Taylor phase is resolved (Sections~\ref{sec:sn_clustering} and \ref{sec:resolvedSNe}). We then follow the gas around the first SN of each galaxy, which explodes into a still pristine ISM, to isolate the effects of a single explosion on parsec scales (Section~\ref{sec:first_sn_effects}). Next, we stack the gas around many SN clusters across cosmic time, in an ISM already shaped by earlier SNe (Section~\ref{sec:phasespace_flow}), and finally take a first look at the response of the galaxy as a whole (Section~\ref{sec:galaxy_wide}). We discuss our results in the context of previous simulations in Section~\ref{sec:discussion}, and summarise our conclusions in Section~\ref{sec:conclusions}.


\section{Simulations and methods}
\label{sec:methods}

\newsavebox{\mygrid}
\sbox{\mygrid}{\includegraphics{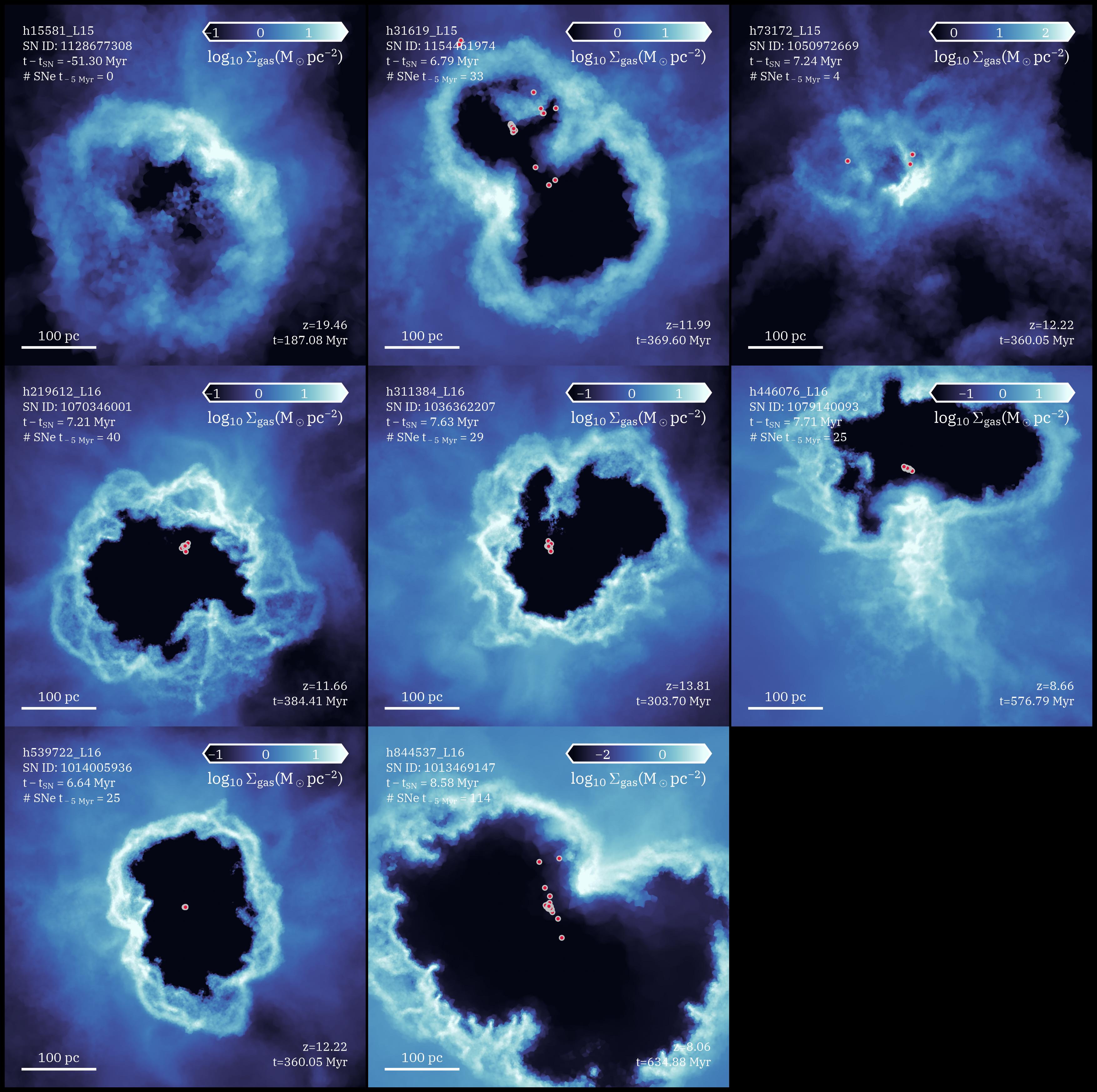}}
\begin{figure*}
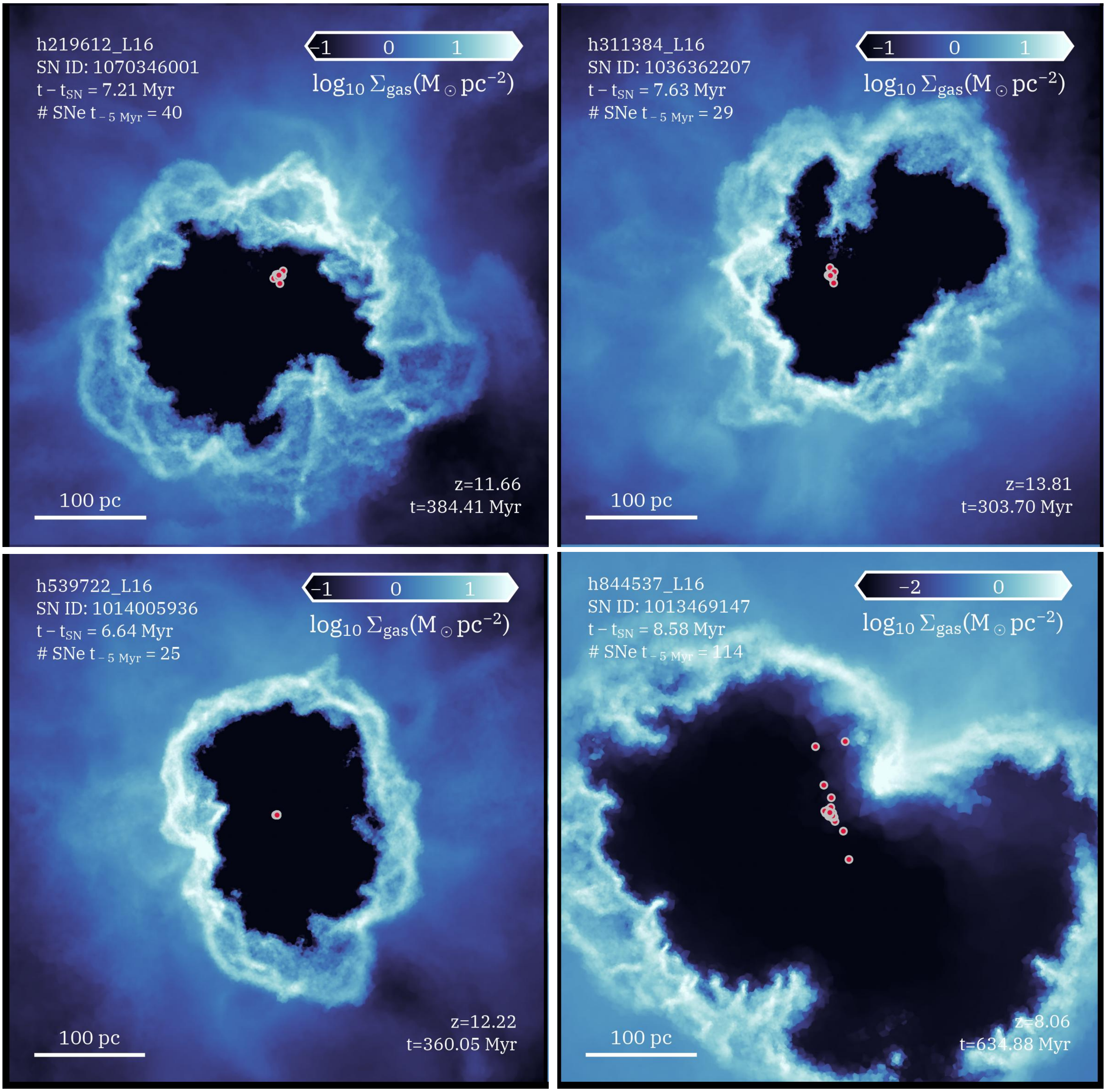

  \centering
  \includegraphics[clip, trim=0pt {0.3333\ht\mygrid} {0.6667\wd\mygrid} {0.3333\ht\mygrid}, width=0.496\textwidth]{plots/maps/first_sn_maps.Masses.depth_50pc.jpg}%
  \hfill
  \includegraphics[clip, trim={0.3333\wd\mygrid} {0.3333\ht\mygrid} {0.3333\wd\mygrid} {0.3333\ht\mygrid}, width=0.496\textwidth]{plots/maps/first_sn_maps.Masses.depth_50pc.jpg}

  \vspace{0.05cm}

  \includegraphics[clip, trim=0pt  0pt {0.6667\ht\mygrid} {0.6667\wd\mygrid}, width=0.496\textwidth]{plots/maps/first_sn_maps.Masses.depth_50pc.jpg}%
  \hfill
  \includegraphics[clip, trim={0.3333\wd\mygrid} 0pt {0.3333\ht\mygrid} {0.6667\wd\mygrid}, width=0.496\textwidth]{plots/maps/first_sn_maps.Masses.depth_50pc.jpg}

  \caption{Supernova-driven bubbles across several galaxies from the VESTRAL simulation suite. We show the gas column density in a slice of 100 physical parsecs centred on the site of the first SN in each galaxy, a few million years after that explosion. We also indicate the locations of other SNe that have exploded within the last 5 million years preceding the snapshot (red circles). As we show in Table~\ref{table:GalSample}, in our VESTRAL galaxies the first explosions may occur as early as $z\sim 17$ and subsequently drive strong galactic-scale outflows.}
  \label{fig:sn-collage}
\end{figure*}

\begin{figure*}
  \centering
  \includegraphics[width=1\linewidth]{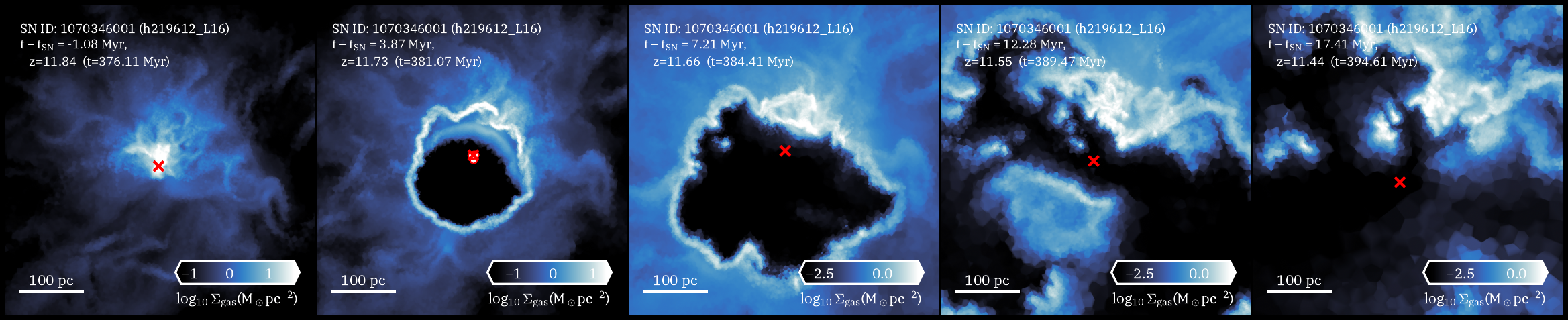}
  \includegraphics[width=1\linewidth]{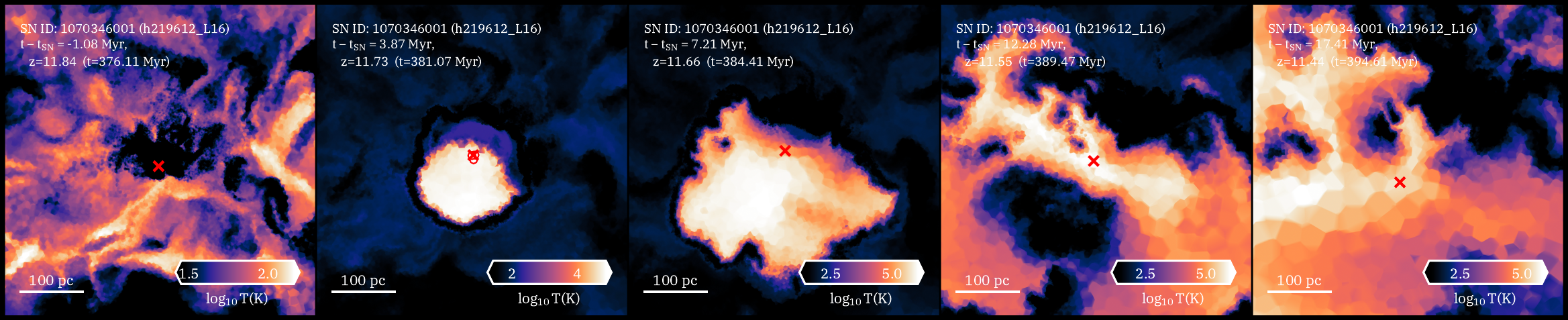}
  \includegraphics[width=1\linewidth]{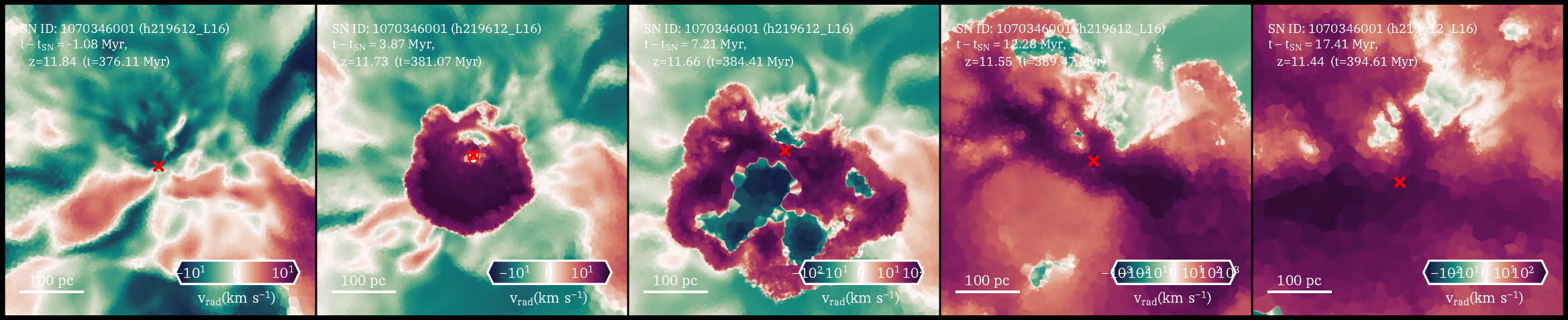}
  \caption{A resolved supernova at $z \sim 12$ sweeping the ISM into a dense shell, and fragmenting as subsequent SNe explode nearby. Here we show the properties of the gas around the explosion of the first SN of an example VESTRAL galaxy. Time runs from left to right, and the top, middle, and bottom rows show the projected gas surface density, mass-weighted temperature, and radial velocity (relative to the central galaxy) along the line of sight, respectively. The maps show a thin slice of 20 physical pc,  centred on the first SN in this galaxy (marked by a cross). The circular markers indicate the SN sites in the same FoV within the last 5 Myr (relative to the snapshot plotted). Soon after the SN, the hot bubble ($T>10^6~{\rm K}$) is fairly localised, appearing as an almost spherical blast wave. Still, as this hot bubble expands, the blast wave scoops up the surrounding ISM into a dense shell, which then fragments and vents hot, fast-moving gas outward as subsequent SNe detonate nearby.}
  \label{fig:sn-time-evol}
\end{figure*}

{\renewcommand{\arraystretch}{1.1}
  \begin{table}
    \begin{center}
      \begin{tabular}{lccccr}
        \hline\hline
        Zoom ID  & $\rm{L_{res}}$ & $M_{\rm halo}$  & $M_{\rm \star,z=5.5}$ & $\rm{z_{SN,0}}$ & $\rm{N_{SN,tot}}$\\
        & $-$            & [$\log\,\MSUN$] & [$\log\,\MSUN$] & $-$             & $-$\\
        \hline
        15581    & L15            & 9.6            & 7.5              & 16.4            & 295,181 \\
        23908    & L15            & 9.6            & 7.7              & 17.3            & 557,220 \\
        31619    & L15            & 9.1            & 7.1              & 12.2            & 146,492 \\
        73172    & L15            & 9.1            & 7.7              & 12.4            & 490,289 \\
        219612   & L16            & 8.7            & 6.7              & 11.8            & 35,883 \\
        311384   & L16            & 8.6            & 6.3              & 14.2            & 30,473 \\
        446076   & L16            & 8.2            & 5.3              & 8.7             & 8,322 \\
        539722   & L16            & 8.3            & 5.6              & 12.5            & 3,767 \\
        844537   & L16            & 8.0            & 4.9              & 8.1             & 691 \\
        \hline
      \end{tabular}
    \end{center}
    \caption{The VESTRAL simulated galaxy sample adopted in this work. Zoom ID refers to the name of each zoom-in simulation and corresponds to the halo index from TNG50 at $z=5.5$ of the corresponding target halo. We focus on the central, i.e. main, galaxy of each zoom, for which we indicate the run resolution considered for the analysis, the total halo mass $M_{\rm 200c}$ and the galaxy stellar mass, both at the final redshift $z=5.5$. In addition, we show the redshift of the first supernova that occurs in each galaxy (see Section~\ref{sec:sample_defs} for details), and the total number of supernovae in that galaxy. The {\tt L15} simulations have a baryonic mass resolution of $24\,\MSUN$ and a dark matter particle mass of $130\,\MSUN$; the {\tt L16} simulations have a factor of eight finer mass resolution ($3\,\MSUN$ baryonic and $16\,\MSUN$ dark matter; see \citealt{Nelson2027a}).
    }
    \label{table:GalSample}
\end{table}}

\subsection{The VESTRAL simulations}
\label{sec:sims}

VESTRAL is a suite of high-resolution cosmological zoom-in simulations of galaxies in the first billion years of cosmic history \citep{Nelson2027a}. The simulations follow galaxy formation and evolution  down to $z=5.5$, spanning halo masses of $M_{\rm halo}\sim10^{8-10}~\MSUN$ and stellar masses of $M_\star\sim10^{5-9}~\MSUN$ at that redshift. VESTRAL leverages the Imladris galaxy formation model \citep{smith_2026}, implemented in the moving-mesh hydrodynamics code {\sc AREPO} \citep{Springel_2010}. The model is designed to explicitly resolve the multiphase structure of the interstellar medium (ISM), individual stars, and the evolution of supernova (SN) remnants. At the highest resolution, the simulations achieve a baryonic mass resolution of $\sim3~\MSUN$ and sub-parsec spatial resolution in the star-forming ISM.

The VESTRAL suite contains 11 zoom-in simulations, whose target haloes are selected at $z=5.5$ from the TNG50 simulation \citep{Pillepich_2019_TNG50,Nelson_2019_TNG50} and re-simulated down to $z=5.5$, adopting the \citet{Planck_2016} cosmology as in TNG50. In this work, we analyse the nine of them currently available at $z=5.5$ at the L15 or L16 resolution levels, using for each the highest resolution available (Table~\ref{table:GalSample}).\footnote{The remaining two, more massive, haloes currently reach $z=5.5$ only at the coarser L14 level and are not considered here.} The L16, L15 and L14 levels correspond to baryonic mass resolutions of $\sim 3$, 24 and 190$~\MSUN$ and dark matter particle masses of 16, 130 and 1040$~\MSUN$, respectively; in the dense ISM ($n_{\rm H} > 100$\,cm$^{-3}$), gas cells have mean sizes of 0.5, 0.8 and 2.0~pc \citep[Table~1 of][]{Nelson2027a}.

The VESTRAL physics includes non-equilibrium primordial cooling and chemistry, coupled to tabulated metal-line cooling using the {\sc GRACKLE} library \citep{smith_grackle_2017}. The simulations follow nine primordial chemical species, including molecular hydrogen, and track 27 individual elements for stellar enrichment. In addition to a redshift-dependent ultraviolet background, the model includes local stellar radiation, photoionization and photoelectric heating, and feedback from stellar winds and SNe. This allows the gas to cool to temperatures as low as the CMB temperature, without imposing any temperature floor.

Star formation occurs in gravitationally unstable gas, identified using a local Jeans mass criterion. We sample stars individually from a \citealt{Kroupa2001} initial mass function (IMF), spanning $0.08-150~\MSUN$. In the high-resolution runs considered here (L15 and L16), stars ($M_\star > 3\,\MSUN$ at {\tt L16}; $M_\star > 5\,\MSUN$ at {\tt L15}) are represented by individual star particles, while lower-mass stars are treated as unresolved stellar populations. The subsequent stellar evolution, including lifetimes, mass and metal return, and feedback energetics, is based on the PARSEC stellar evolution tracks \citep{PARSEC_Costa2025}. This lets the simulations track the timing and spatial distribution of individual SN explosions consistent with their pre-SN feedback, without relying on an IMF-averaged SN feedback rate \citep[e.g.][]{smith_2021_sensitivity}.

VESTRAL also follows the seeding, growth, dynamics, and feedback of massive black holes (BHs). In particular, we form $M_{\rm seed} = 1000 \,\rm{M}_\odot$ intermediate mass black holes that then accrete from their surrounding gas according to the Bondi-Hoyle-Lyttleton model. BH motion is explicitly resolved, and BHs release feedback energy in a continuous, purely thermal mode \citep[for details, see][]{Nelson2027a}.

As the bulk of our analysis is focused on the impact of supernova explosions, we describe this aspect of the model in more detail.

\subsection{Details of the SN feedback implementation}

The VESTRAL simulations explicitly follow individual, time-resolved SN explosions using the Imladris model feedback implementation \citep{smith_2026}. The timing of these explosions is determined by the stellar lifetimes and end-of-life fates obtained from the PARSEC stellar evolution tracks \citep{Costa2025}. Stars with initial masses of $\sim 8-24~\MSUN$ explode as core-collapse SNe, each event injecting $E_{\rm SN}=10^{51}$ erg of energy, together with mass and metals, into the surrounding ISM; more massive stars can instead end their lives as pulsational pair-instability or pair-instability SNe. The model also includes Type Ia SNe, with their occurrence determined by a delay-time distribution. Throughout this paper, unless otherwise specified, ``SNe'' refers to all SN events in the simulations, i.e. core-collapse, (pulsational) pair-instability, and Type Ia SNe, all of which inject $10^{51}$\,erg.

In VESTRAL, SN feedback uses a hybrid thermal-momentum injection scheme that depends on whether the Sedov-Taylor (ST) phase of the SN remnant is likely to be numerically well resolved. Following \citet{kim_2015}, the characteristic shell-formation radius is 
\begin{equation}
  r_{\rm shell} = 30~{\rm pc}
  \left(\frac{E_{\rm SN}}{10^{51}~{\rm erg}}\right)^{0.29}
  \left(\frac{\rho}{1.4m_{\rm p}~{\rm cm}^{-3}}\right)^{-0.46},
  \label{eq:rshell}
\end{equation}
where $\rho$ is the gas-cell density hosting the SN and $m_{\rm p}$ is the proton mass. This relation assumes solar metallicity ($Z = Z_\odot$). At sub-solar metallicities, as expected for most gas in $z > 5.5$ dwarfs, metal-line cooling is weaker and the true shell-formation radius is larger \citep[e.g.][]{martizzi_2015}. Eq.~\eqref{eq:rshell} is therefore a conservative estimate  when used to evaluate the extent to which a given SN is well resolved.

\citet{kim_2015} show that $r_\mathrm{shell}$ must be resolved by at least three resolution elements to achieve numerical convergence. The implementation of SN feedback in the Imladris model takes a more conservative choice when deciding the manner in which it injects feedback energy. If the diameter of the host gas cell (treating it as a sphere) is smaller than $0.1\,r_{\rm shell}$, the ST phase is considered highly resolved.\footnote{This is more conservative than $1 /3 r_{\rm{shell}}$ used by many other schemes.} In this case, the SN energy is injected purely as thermal energy into the host gas cell, and the radial momentum is generated self-consistently as the hydrodynamic solver follows its expansion through the ST phase.
When this resolution criterion is not satisfied, 
Imladris injects SNe via a ``mechanical feedback'' scheme; a detailed description is given in \citet{smith_2026}, but the relevant details are as follows.
The SN feedback is distributed between the host cell and its neighbouring Voronoi cells. The host cell receives $5$ per cent of the injected energy, while the remaining energy is distributed among its natural Voronoi neighbours (typically $\sim$20), both as thermal energy and radial momentum. The injected momentum is boosted to enforce energy conservation, compensating for the unresolved ST phase, assuming a kinetic energy fraction of $f_{\rm kin}=0.28$ during the energy-conserving ST phase. This is capped at the terminal momentum of the SN remnant, which depends on the ambient gas density and metallicity \citep{Kimm2015}.
\citet{smith_2018} showed that when the ST phase is well resolved, thermal dump and mechanical feedback schemes converge well with each other; this means there is little penalty for using a conservative prescription when deciding whether to perform thermal dump versus mechanical feedback.

At the high spatial and mass resolution of VESTRAL, a substantial fraction of SNe satisfy the resolved criterion, so that their evolution follows from thermal energy injection rather than from a prescribed momentum (Section~\ref{sec:resolvedSNe}). This makes VESTRAL well suited to study the development of SN-driven bubbles, their interaction with the surrounding multiphase ISM, and the resulting gas motions.

\subsection{Galaxy sample and regimes of focus}
\label{sec:sample_defs}

Table~\ref{table:GalSample} presents the VESTRAL galaxies we consider in this study. All are the central, i.e. main, galaxy of the nine target haloes (Section~\ref{sec:sims}). For each galaxy, we consider the highest-resolution run available. 

At $z=5.5$, our current sample spans halo masses of $M_{\rm 200c} \sim 10^{8.0-9.6}\,\MSUN$ and stellar masses of $M_\star \sim 10^{4.9-7.7}\,\MSUN$, i.e. from ultra-faint-like dwarfs to galaxies with stellar masses comparable to the faintest ones currently observed with \textit{JWST}. The four most massive galaxies are simulated at L15 and the five least massive at L16. Over the first billion years, they host between $\sim 700$ and hundreds of thousands SNe each.

Throughout this work, we focus on the gas of the central galaxy of each target halo, followed back in time along its main progenitor branch in the SubLink merger trees \citep{Rodriguez-Gomez_2015}. Since there is no unique definition of a galaxy's (gaseous) extent, we consider all gas cells within a sphere of radius $0.25\,\RTWOC$ around the galaxy centre, i.e. the position of the most bound particle of the central subhalo according to \textsc{subfind} \citep{Springel2001}, with $\RTWOC$ the radius of its host halo at each snapshot. We include all gas cells within this sphere, irrespective of whether they are gravitationally bound to the galaxy or belong to its host FoF halo. This region encompasses the ISM as well as what could be the innermost circumgalactic medium, where SN-driven outflows are launched. The same aperture defines which SNe belong to the galaxy (e.g. its first SN, $z_{\rm SN,0}$).

\subsection{SN clustering and SN properties}
\label{sec:SNprops}

Supernovae can frequently cluster, both in space and time, and to identify clustered SNe, we use a spatio-temporal friends-of-friends (FoF) analysis with a spatial linking length, $r_{\rm link}$ and linking time, $t_{\rm link}$. We adopt $t_{\rm link}=10$\,Myr in time, and $r_{\rm link} =  20$ pc in space, for all the galaxies we consider in this study.

We also wish to assess the degree to which our SNe are numerically well resolved. We do this by comparing the spatial resolution of gas where SNe are injected to the shell-formation radius, $r_\mathrm{shell}$ (Eq.~\ref{eq:rshell}). The {\sc AREPO} mesh is unstructured, so for simplicity, in what follows we take the approximation that cells can be modelled as spheres, resulting in a definition of the cell diameter as $d_{\rm cell} = 2\,[3m_{\rm cell}/(4\pi\rho)]^{1/3}$.

Our first definition of ``resolvedness'' comes from properties of the host-cell alone. For every SN in the simulation, we record the density of the host cell. We do not, however, record its mass, so in our analysis we assume that all gas cells have the target resolution of the simulation ({\sc AREPO}'s refinement scheme keeps cells within a factor of two of the target). For a given resolution, this makes $d_{\rm cell}$ a function of density alone. Our SN all explode with an energy of $10^{51}\,\mathrm{ergs}$, so $r_\mathrm{shell}$ is also a function of density alone (see Eq.~\ref{eq:rshell}), with a steeper slope of -0.46. Resolving $r_\mathrm{shell}$ by some multiple of $d_\mathrm{cell}$ therefore corresponds, for a given target gas mass, to a single density threshold above which SNe are not resolved by that definition. \citet{kim_2015} show that $d_\mathrm{cell} / r_\mathrm{shell} \leq 1/3$ for convergent results. We adopt this definition as our main definition of resolved SNe (as used in many other works), corresponding to number density threshold of $10^{-2.7}\,\mathrm{cm^{-3}}$, $10^{-0.3}\,\mathrm{cm^{-3}}$ and $10^{2.1}\,\mathrm{cm^{-3}}$ for our L14, L15 and L16 resolution levels, respectively. We also consider a stricter definition, $d_\mathrm{cell} / r_\mathrm{shell} \leq 1/10$, which is equivalent to the criterion used in the Imladris model when determining whether to inject the SN via thermal dump vs mechanical injection. This corresponds to density thresholds of $10^{-6.8}\,\mathrm{cm^{-3}}$, $10^{-4.5}\,\mathrm{cm^{-3}}$ and $10^{-2.1}\,\mathrm{cm^{-3}}$ for our L14, L15 and L16 resolution levels, respectively.

These simple density thresholds, however, assume that the surrounding ISM has a constant density equal to that of the host-cell within the predicted $r_\mathrm{shell}$. In a clumpy, multiphase ISM, dense explosion sites often occur near local density maxima inside star-forming clouds or compressed shells, from which the gas density drops off steeply into surrounding lower-density channels. Estimating the shell-formation radius from the density of the host cell alone may therefore provide a significant underestimate.

We attempt to account for these effects and provide an alternative estimate of resolvedness by examining the distribution of gas on scales larger than the host--cell alone. The necessary gas properties required for this post-processed analysis are only available in simulation snapshots, not at the exact moment of a SN. For each snapshot, we examine gas within 30~pc\footnote{Physical (proper) units, as for all lengths throughout this paper unless explicitly stated otherwise.} of SN progenitors that will explode within the next 0.5~Myr. We compute the average density from the mass within this volume, which we use to estimate $r_\mathrm{shell}$. We take the cell diameter as the $60 / N_{\rm cell}^{1/3}$ pc, where $N_{\rm cell}$ is the number of gas cells within the sphere. The ratio $d_\mathrm{cell} / r_\mathrm{shell}$ can then be used to assess resolvedness as before. Note, however, that this metric should be treated as indicative rather than definitive, as the \citet{kim_2015} analysis did not consider a spatial resolution that varies within the shell-formation radius, nor a large scale declining density profile.

\subsection{Selecting and following the gas around SNe}
\label{sec:tracers}

We follow the Lagrangian evolution of the gas to study how individual fluid parcels evolve in space and time as a consequence of SN explosions. To do so, we use the Monte Carlo tracer particles \citep{genel_2013,Nelson_2013}. In this method, tracers follow the underlying baryon flow via the mass flux, subject to discreteness noise, and can move between gas cells, between gas and stars, and from gas into black holes. All simulations in the VESTRAL suite are initialised with one tracer per gas cell.

To follow the gas around SNe, we select tracers in a spherical volume with a radius of $50$ pc around each supernova, at the snapshot just before it explodes: in the following, we refer to the corresponding gas as ``gas around SNe''. This radius corresponds to the shell-formation radius (Eq.~\ref{eq:rshell}) of a single SN exploding in gas with $n_{\rm H} \approx 0.3$\,cm$^{-3}$: it thus encloses the Sedov-Taylor phase of SNe exploding in denser gas, while sampling only the inner part of remnants expanding into more diffuse surroundings (see Section~\ref{sec:resolvedSNe}). Depending on the ambient density, the gas around a SN thus includes gas that will be shock-heated by the blast wave, gas that will be swept up into its shell and, for SNe exploding in dense gas, gas beyond the remnant that may remain largely unaffected by it.

We follow these tracers across consecutive snapshots from $\sim 20$ Myr before to $\sim 150$ Myr after the SNe. 

For every individual supernova the simulations record (a) the spatial location and time of the event, (b) the velocity and age of the progenitor star, and (c) the gas density, temperature, and metallicity of the host gas cell (see also Section~\ref{sec:SNprops}). Identifying SN clusters (Section~\ref{sec:SNprops}) reduces the total number of SNe we need to track in our analysis, since, for a given SN cluster, its members largely affect the same parcels of gas.

For the stacked analysis of Section~\ref{sec:phasespace_flow}, we randomly sample 20 per cent of the SN clusters within the fiducial aperture (Section~\ref{sec:sample_defs}) of each of our galaxies, select the tracers within 50 pc of the first SN of each cluster just before it explodes (i.e. the gas around SNe as defined above), and follow them for 150 Myr. The sampling is for computational efficiency and restricted to up to 20,000 SN clusters. 

To visualize how the gas moves across the density-temperature plane, for each tracer and each pair of consecutive snapshots we compute its rate of change in this plane, $(\dot{x}, \dot{y}) = (\Delta\log_{10} n_{\rm H}/\Delta t,\, \Delta\log_{10} T/\Delta t)$, and average it, weighted by mass or by energy, in $64 \times 64$ bins of $(n_{\rm H}, T)$, masking bins with fewer than ten tracer intervals. The resulting streamlines show the average motion in each pixel, i.e. trace the mean drift in each bin, not the path of any individual tracers: where tracers move in different directions -- e.g. cycling between the cool phase and the $\sim10^4$\,K photoionized phase -- their motions partly cancel, and the mean drift is slow. Moreover, with snapshots spaced by $\sim2-4$\,Myr, rapid heating followed by expansion or cooling appears as diagonal, rather than vertical-then-horizontal, features; the 50 pc selection misses the later evolution of gas that has reached galactic scales; and, over 150 Myr, the tracked gas can experience several cycles of star formation and SN feedback \citep{Nelson2027a, Smith2027}.

\subsection{Properties of the ISM gas, including kinematics}
\label{sec:defs}

We use the mass-weighted velocity dispersion $(\sigma)$ to quantify galaxy-wide kinematics, defined as:
\begin{align}
  \langle v_{w} \rangle &= \frac{\sum_{j} m_j v_{j} }{\sum_{j} m_j}\\
  \sigma ^2_{w} &= \frac{\sum_{j} m_j v_{j}^2}{\sum_{j} m_j} - \langle v_{w} \rangle^2
  \label{eq:sigma}
\end{align}
where $j$ indexes all gas cells in the region of interest, and $m_j$ is the mass of gas cell $j$, and $v_j$ is the gas-cell velocity, $v_j= \sqrt{v_{j, x}^2 + v_{j, y}^2 + v_{j, z}^2}$. We also decompose the velocity field into bulk and local components. We define the bulk velocity as the mass-weighted mean velocity of the gas calculated from the $k=30$ nearest neighbours ($k$-NN) of each gas cell, and the local velocity as the residual velocity after subtracting the bulk velocity from the total velocity. We calculate the local velocity dispersion, using Eq.~\eqref{eq:sigma} with the local velocities.
All velocities are always relative to the motion of the primary subhalo (i.e. the central galaxy).

\section{Results}
\label{sec:results}

In VESTRAL galaxies, SNe explode into a highly structured ISM and, within a few Myr, carve underdense bubbles bounded by dense shells, as shown by the gas column density around the first SN of a subset of our galaxies (Fig.~\ref{fig:sn-collage}) and around successive SNe in {\tt h219612} over time (Fig.~\ref{fig:sn-time-evol}). Moreover, SNe do not explode in isolation and are often clustered in both space and time.

In Fig.~\ref{fig:sn-collage}, gas column density maps are shown a few Myr after the first SN in each galaxy. Each map is 500 pc wide with a projected depth of 100 pc. The red circles indicate additional SNe within the FoV in the last 5 Myr, relative to the snapshot. Within a few Myr after the SNe, feedback creates expanding blast waves that sweep the surrounding ISM into dense shells. These SN-blown bubbles and their shells extend over tens to hundreds of pc. 

In Fig.~\ref{fig:sn-time-evol}, the top panels show gas column density as in Fig.~\ref{fig:sn-collage} whereas the middle and bottom panels show the mass-weighted temperature and radial velocities (relative to the central galaxy) along the LoS, respectively.\footnote{Individual gas cells are visible in these 20\,pc thin projections, as linear features arising from the polyhedra of the Voronoi mesh.} 
The central red cross marks the reference position, i.e. the location of the first SN, while red circles (visible at $t-t_{\rm SN}$ = 3.87 Myr) indicate subsequent SN events in the last 5 Myr within the FoV.

The VESTRAL snapshot cadence is short enough ($\sim 2-4$\,Myr) to capture the detailed development of SN-driven gas motions. Here, we show a select few snapshots spanning from just before the initial SN to $\sim$17 Myr after. The maps show that thermal feedback from the initial SN drives a nearly spherical, expanding hot bubble. As additional stars nearby explode as SNe, the bubble expands rapidly (generating outflows at $\sim10^3$ km/s) and inhomogeneously. Note that the colour-bar ranges adjust dynamically after the initial snapshot to capture this extreme shift in velocity, temperature, and density.

This expanding bubble is easily identified by a shell of dense gas sweeping up the ambient medium. As the hot bubble expands and more SNe detonate, the shell dissipates and fragments ($t-t_{\rm SN}>10$ Myr). This allows the enclosed hot gas to break free and vent into the surrounding medium, sweeping up and displacing the bulk of the initially cold ($T < 300$ K) dense ISM out of the central region, while filling the evacuated cavity with diffuse $T \gtrsim 10^6$ K gas.


\subsection{Demographics and clustering of SN explosions in galaxies in the first billion years}
\label{sec:sn_clustering}

\begin{figure}
  \centering
  \includegraphics[width=1\linewidth]{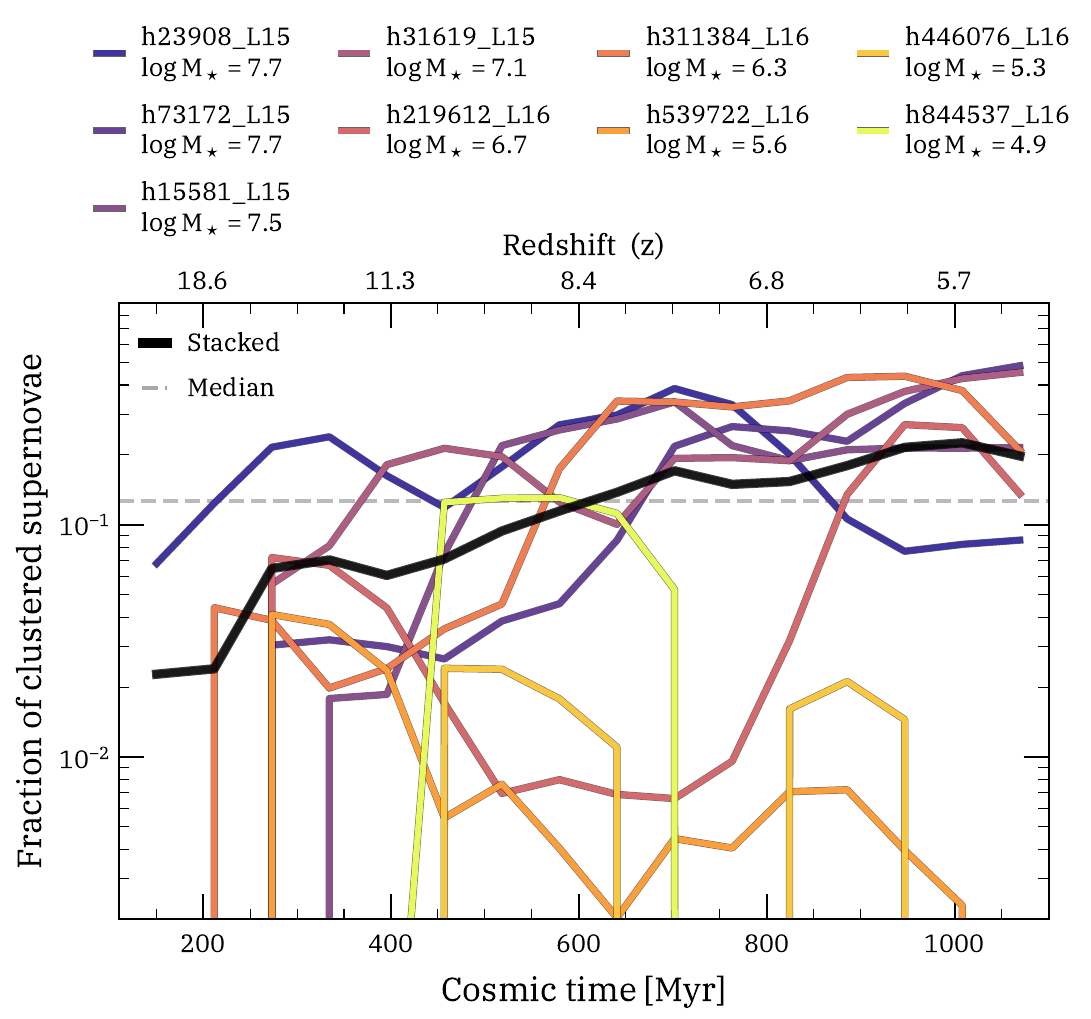}
  \caption{{\bf Supernovae clustering in VESTRAL as a function of time across different simulations.} Supernova clusters are identified using a spatio-temporal friends-of-friends ({\tt FoF}) algorithm (Section~\ref{sec:SNprops}), within the galaxy of the target halo (i.e $0.25 \RTWOC$). Each curve represents one galaxy, and the black curve shows stacked result across all simulations. The dashed horizontal line shows the median clustering fraction across all simulations until $z=5.5$. As the {\tt FoF} clustering parameters are somewhat arbitrary, these curves mostly reveal relative differences between galaxies.
  }
  \label{fig:SN_cluster_frac}
\end{figure}

Across our galaxy sample, the first SNe inside the central galaxy ($< 0.25\,\RTWOC$) explode between $z_{\rm SN,0} = 17.3$ and $8.1$, typically occurring earlier in more massive haloes (Table~\ref{table:GalSample}). Subsequent SNe are often clustered (Section~\ref{sec:SNprops}), and Fig.~\ref{fig:SN_cluster_frac} shows the fraction of SNe occurring in clusters as a function of cosmic time.

Across the full sample, the median clustered fraction is $\approx 12$ per cent (dashed horizontal grey line), with the combined stack (black thick curve) rising from $3 - 6$ per cent at $z \gtrsim 11$ ($t \lesssim 400$ Myr) to $18 - 19$ per cent by $z = 5.5$.

The time evolution of the SN clustering fraction reflects the diverse assembly and star-formation histories across our VESTRAL galaxies. For example, our lowest-mass galaxy, {\tt h844537} ($M_\star = 10^{4.9}\,\MSUN$, yellow-green), forms its stars in essentially a single burst, briefly reaching a $10 - 13$ per cent clustered SN fraction around $t \approx 450 - 700$ Myr before star formation and SN activity shut off completely. Slightly more massive dwarfs ({\tt h446076} and {\tt h539722}, $M_\star = 10^{5.3 - 5.6}\,\MSUN$) undergo small, intermittent episodes that keep their clustered fractions low ($\lesssim 0.5 - 4$ per cent). 

In contrast, star formation in {\tt h219612} ($M_\star = 10^{6.7}\,\MSUN$, rose) proceeds smoothly between $t \approx 450$ and $750$ Myr, keeping SN clustering below $\sim 1$ per cent, before a major late-time starburst at $t \gtrsim 800$ Myr ($z \lesssim 6.5$) drives the clustered fraction above $20$ per cent. Most of our higher-mass systems (e.g. {\tt h31619}, {\tt h15581}, and {\tt h73172}) experience repeated bursts that push their clustered fractions to $20 - 40$ per cent by $z = 5.5$. {\tt h23908} ($M_\star = 10^{7.7}\,\MSUN$, dark blue) peaks at $\sim 35$ per cent during intense early bursts ($t \approx 600 - 750$ Myr) but later settles into a sustained, rotationally supported gas disc at $t \gtrsim 800$ Myr \citep{Anirudh2027_disc}. Once star formation spreads across this disc, its clustered SN fraction drops back to $\sim 10$ per cent. 

Spatio-temporal clustering has a strong impact on the efficiency of stellar feedback. Previous idealised and cosmological simulations show that, while isolated SNe rapidly lose mechanical energy to radiative cooling, SNe strongly clustered in space and time maintain high mechanical efficiency. By exploding within already hot, low-density superbubbles carved out by preceding SNe, clustered SNe overlap and therefore avoid catastrophic radiative losses \citep[see e.g.][]{sharma_hot_2014, yadav_how_2017, fielding_clustered_2018, smith_efficient_2021}. 
Consequently, the enhanced spatio-temporal clustering we find in our higher-mass systems is expected to enable superbubbles to break out of the dense ISM, driving powerful, multiphase galactic winds. 
More massive galaxies tend to host more highly clustered supernova feedback, likely because they can support the high gas surface densities required for intense, bursty star formation.

\subsection{Resolved SN explosions}
\label{sec:resolvedSNe}

\begin{figure}
  \centering
  \includegraphics[width=1\linewidth]{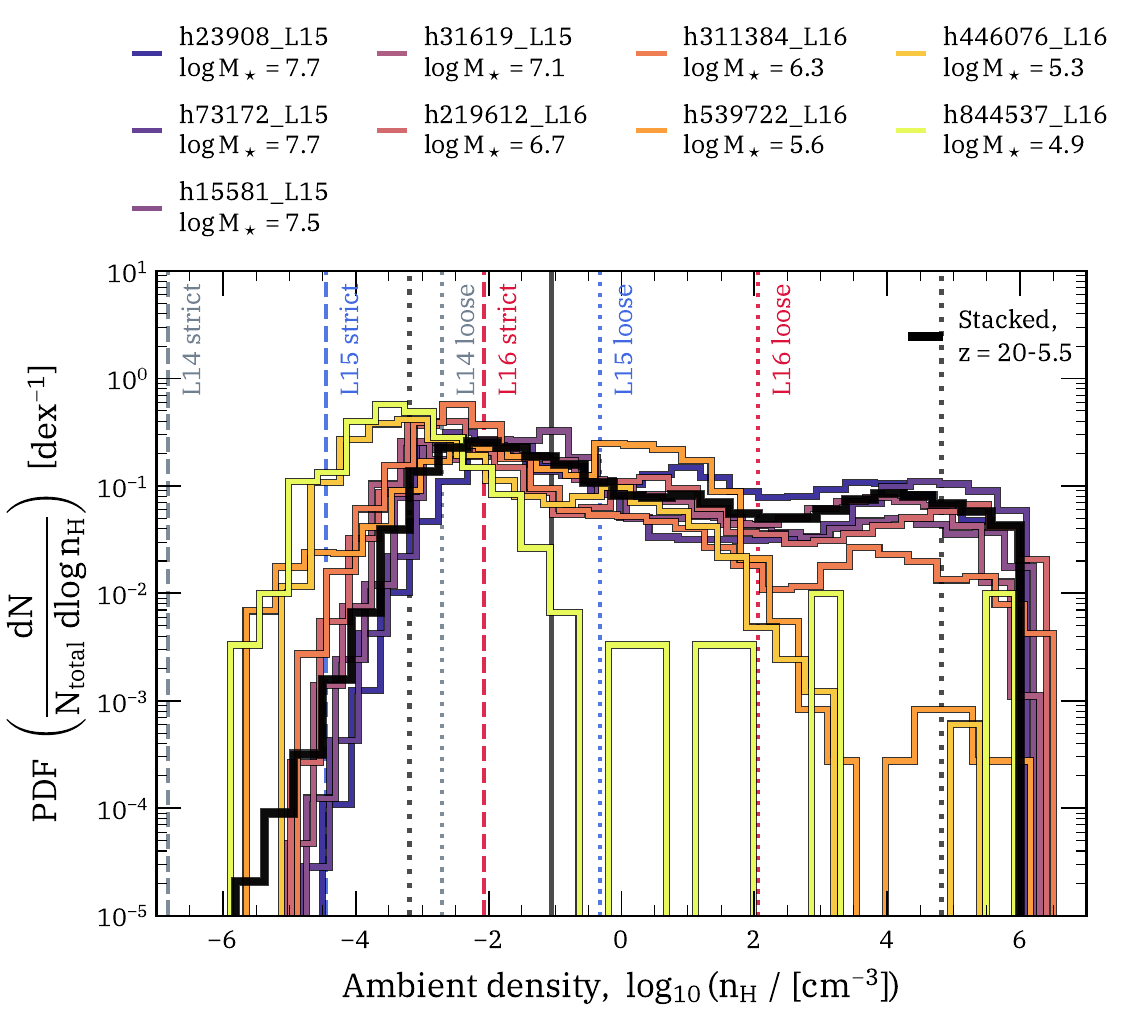}
  \caption{{\bf Ambient gas densities at SN explosion sites across VESTRAL galaxies.} Histograms show the host-cell hydrogen number density ($\nh$) at the exact moment each SN explodes, for individual galaxies (coloured curves) and the combined stack down to $z = 5.5$ (thick black curve). Vertical dark-grey solid and dotted lines mark the median ($0.09\,\cc$) and the $5^{\rm th}$ and $95^{\rm th}$ percentiles ($6\times 10^{-4}$ and $7\times 10^{4}\,\cc$) of the stacked distribution; more than half of all SNe detonate in diffuse gas ($\nh < 1\,\cc$). Coloured vertical lines mark the analytical target-mass density thresholds $n_{\rm H,thr}$ below which SNe satisfy our strict single-cell pure-thermal switch ($d_{\rm cell} < 1/10\,r_{\rm shell}$; dashed), as well as the standard Sedov-Taylor resolution criterion ($d_{\rm cell} < 1/3\,r_{\rm shell}$; dotted) at {\tt L14} (grey), {\tt L15} (blue), and {\tt L16} (red).}
  \label{fig:SN_ambient_density}
\end{figure}

\begin{figure}
  \centering
  \includegraphics[width=1\linewidth]{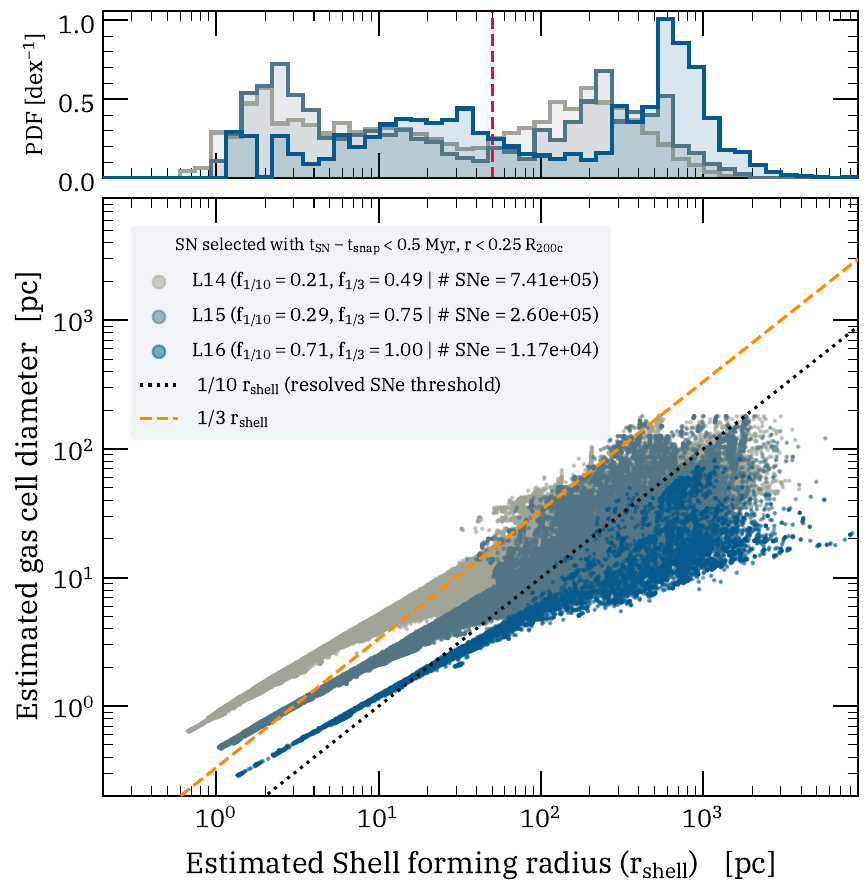}
  \caption{{\bf Local gas-cell diameter versus shell-formation radius across resolution levels.}
    {\bf Bottom panel:} Estimated gas-cell diameter within a $30$~pc aperture around imminent SN progenitor stars in the preceding snapshot, plotted against each event's estimated shell-formation radius (computed via Eq.~\ref{eq:rshell}), for central-galaxy SNe ($r < 0.25\,\RTWOC$) exploding within $t_{\rm SN} - t_{\rm snap} < 0.5$~Myr across {\tt L14} (grey), {\tt L15} (slate), and {\tt L16} (blue). The black dotted and orange dashed lines mark the $1/10\,r_{\rm shell}$ and $1/3\,r_{\rm shell}$ thresholds, with the corresponding resolved fractions ($f_{1/10}$, $f_{1/3}$) and SN counts listed in the legend.
    {\bf Top panel:} Marginal probability distributions of $r_{\rm shell}$ for the selected SNe at each resolution level. The vertical red dashed line indicates our aperture for tracer selection. In VESTRAL galaxies, 71 (100) per cent of all SNe at the L16 resolution are well resolved, according to a strict (loose) criterion -- see text for details.}
  \label{fig:SFRadius}
\end{figure}

Fig.~\ref{fig:SN_ambient_density} presents the distribution of ambient hydrogen number densities ($\nh$) in the Voronoi cells hosting a SN recorded at the exact moment of explosion across our nine VESTRAL galaxies. In the combined stack (thick black histogram), explosion environments span more than eight orders of magnitude in density, with $5^{\rm th}$ and $95^{\rm th}$ percentiles of $\nh \approx 6\times 10^{-4}$ and $7\times 10^{4}\,\cc$ (vertical grey dotted lines) and a median of $\nh \approx 0.09\,\cc$ (vertical solid grey line). 

More than half of all SNe explode in diffuse gas ($\nh < 1\,\cc$) evacuated by pre-SN photoionization, stellar winds, and earlier (clustered) SNe. In our lowest-mass galaxies ($M_\star \le 10^{5.6}\,\MSUN$), explosions occur almost exclusively in this diffuse regime, whereas more massive galaxies ($M_\star \ge 10^{6.3}\,\MSUN$) retain dense star-forming clouds that populate an extended high-density tail ($\nh \sim 10^{2} - 10^{6}\,\cc$).
These explosion densities correspond to shell-formation radii (Eq.~\ref{eq:rshell}) spanning $0.1 - 880$~pc (5th-95th percentiles).

For a given resolution level, in Fig.~\ref{fig:SN_ambient_density} we mark with coloured vertical lines the density threshold below which SNe are resolved
according to the host--cell density metric (see Section~\ref{sec:SNprops}). We show both the standard ``loose'' metric adopted by most of the literature ($d_{\rm cell} < 1/3\,\,r_{\rm shell}$), as well as a more strict requirement ($d_{\rm cell} < 1/10\,\,r_{\rm shell}$). When we consider all SNe within $0.25\,\RTWOC$, the fraction of resolved explosions by the loose definition is $7$~per cent at {\tt L14}, $56$~per cent at {\tt L15}, and $87$~per cent at {\tt L16}. Under the more conservative strict definition, $50$~per cent of SNe are resolved at {\tt L16} (versus $\lesssim 0.2$~per cent at {\tt L14} and {\tt L15}).\footnote{These average L16 fractions are heavily influenced by the most massive L16 galaxy (h219612), whose intense late-time starburst near $z \sim 6$ produces nearly half of all {\tt L16} SNe and populates a dense $\nh > 10^{2}\,\cc$ tail.}

As described in Section~\ref{sec:SNprops}, these metrics rely on the density of the host-cell alone and so may underestimate the resolvedness of SNe as the gas density drops off away from dense star forming regions. In Fig.~\ref{fig:SFRadius}, we hence use the properties of gas on 30~pc scales around SN progenitors (restricting the analysis to stars within $0.25\,\RTWOC$ of the galaxy) to estimate the effective shell-formation radius and spatial resolution on the relevant spatial scales (see Section~\ref{sec:SNprops} for the details of how these are calculated). We show all available {\tt L14}, {\tt L15}, and {\tt L16} simulations, with the top panel giving the corresponding $r_{\rm shell}$ distributions (where {\tt L16} peaks at larger $r_{\rm shell}$ because the {\tt L16} subset comprises our five lower-mass dwarfs). Under the strict $d_{\rm cell} < 1/10\,r_{\rm shell}$ criterion (black dotted line), the snapshot-measured resolved fraction is $71$~per cent at {\tt L16} , $29$~per cent at {\tt L15} , and $21$~per cent at {\tt L14}. With the commonly adopted  $d_{\rm cell} < 1/3\,r_{\rm shell}$ criterion for resolving SNe (orange dashed line), the resolved fraction reaches $100$~per cent at {\tt L16}, $75$~per cent at {\tt L15}, and $49$~per cent at {\tt L14}.

\begin{figure*}
  \centering
  \includegraphics[width=0.8\textwidth]{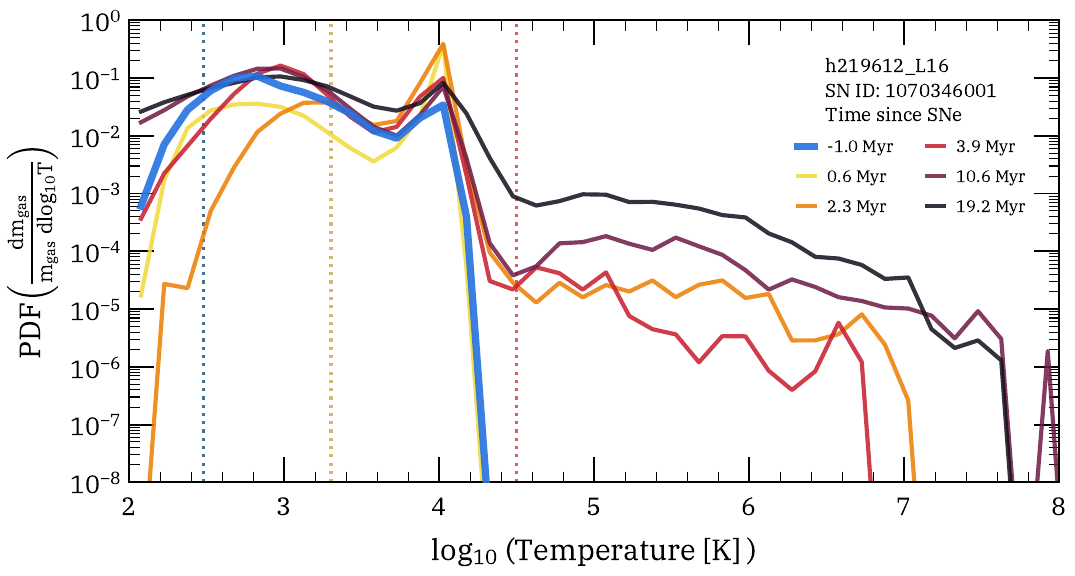}
  \includegraphics[width=0.9\textwidth]{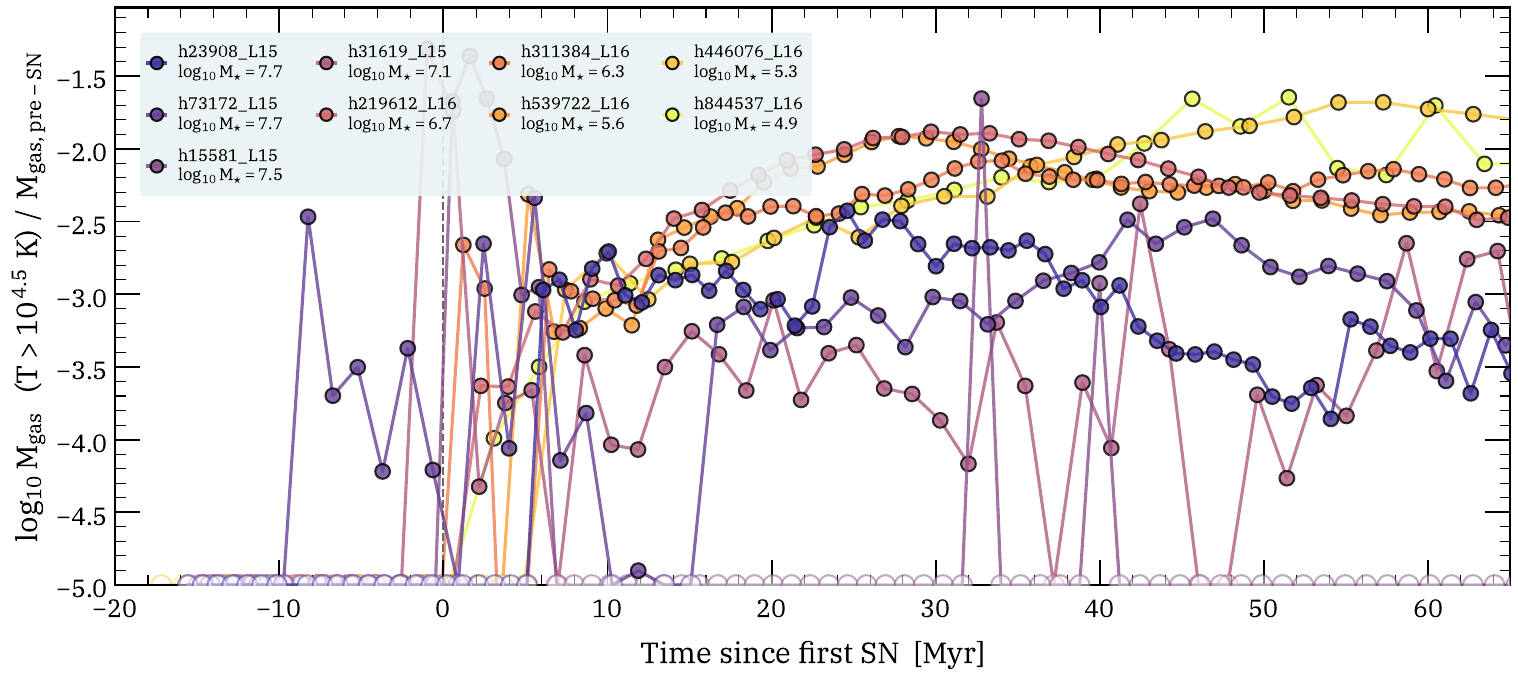}
  \caption{\textbf{SN explosions create a $> 10^6$\,K hot phase containing a small fraction of the surrounding ISM mass.} \textbf{Top panel:} Mass-weighted temperature PDFs of the gas around the first SN in {\tt h219612}, at $z\sim12$ shown just before detonation ($-1.0$ Myr, thick blue) and at subsequent epochs up to $19.2$ Myr (thin coloured curves). Vertical dotted lines mark $T = 300$ K (blue), $2000$ K (tan), and $10^{4.5}$ K (red). Gas at $T > 10^{4.5}$ K appears only after the SN explodes, reaching $T > 10^{7}$ K as subsequent clustered SNe detonate, while most of the tracked mass remains below $10^{4.5}$ K. \textbf{Bottom panel:} Evolution of the hot-gas mass fraction ($T > 10^{4.5}$ K, normalised by the initial $50$ pc gas mass $M_{\rm gas,pre\text{-}SN} \sim 10^{4.6 - 5.2}\,\MSUN$) around the first SN of each galaxy; open markers at the bottom axis denote snapshots with zero hot gas. Across the sample, the hot phase peaks at $\sim 0.1 - 2$ per cent of $M_{\rm gas,pre\text{-}SN}$ and appears as a consequence of SN explosions.}
  \label{fig:first_sn_temp}
\end{figure*}

\begin{figure*}
  \centering
  \includegraphics[width=0.8\textwidth]{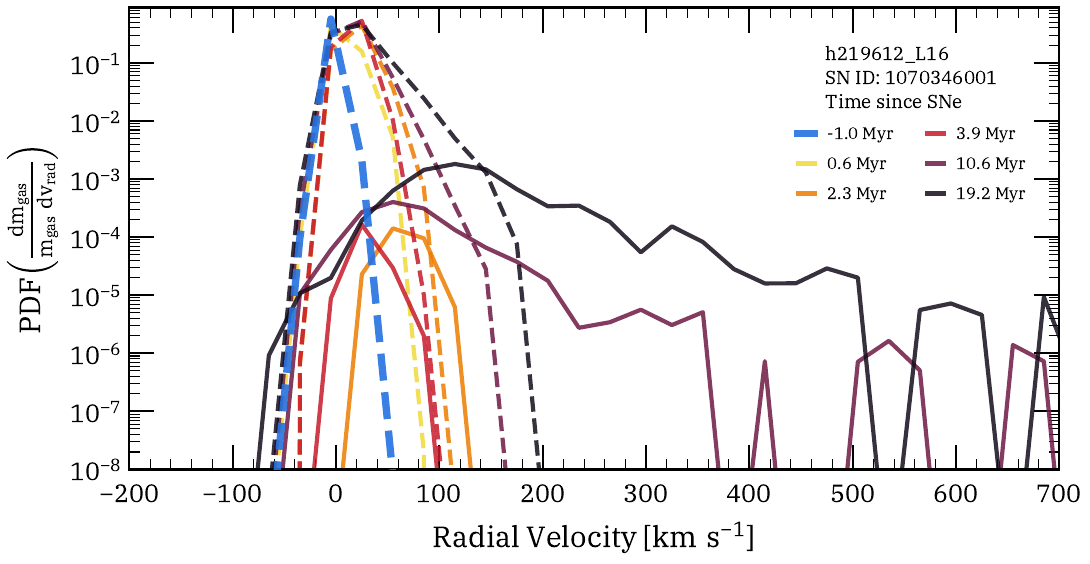}
  \includegraphics[width=0.9\textwidth]{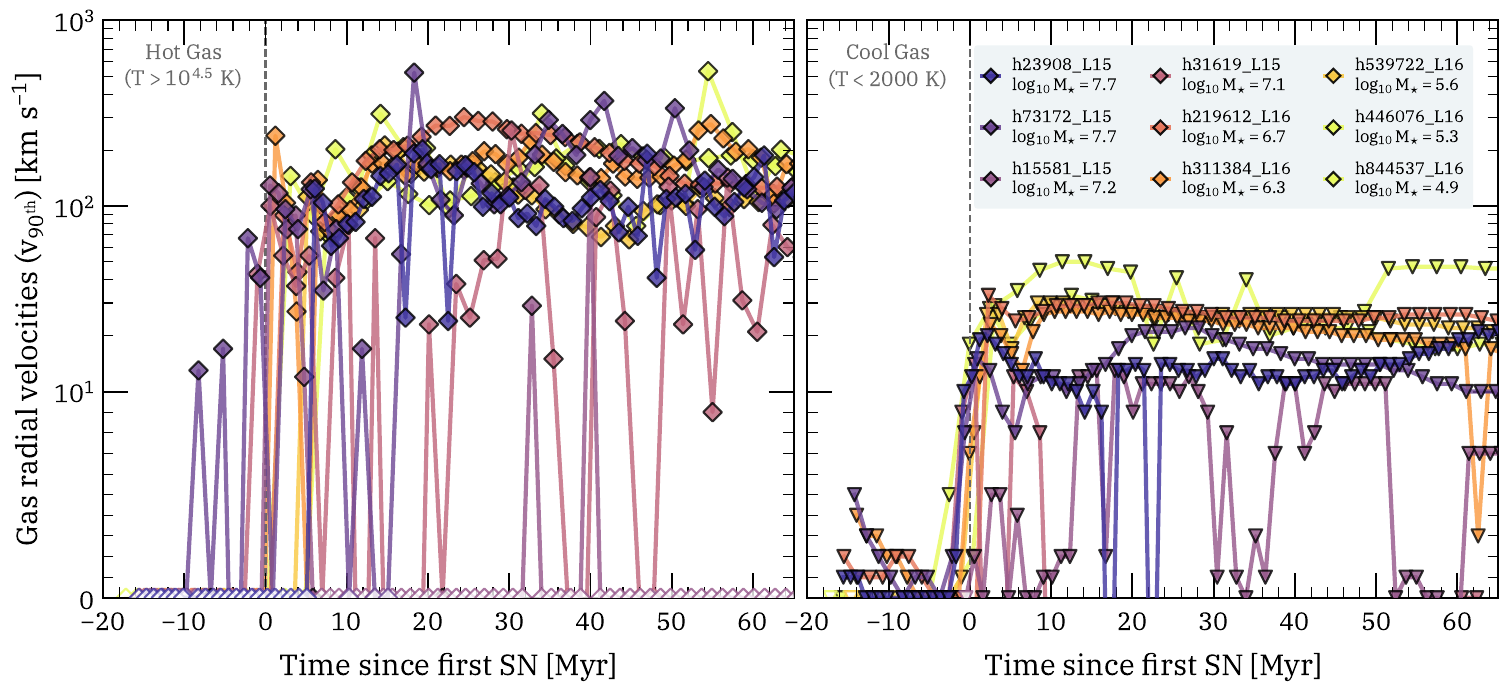}
  \caption{\textbf{SN explosions drive fast motions in the hot gas and slower ones in the cool and warm gas.} \textbf{Top panel:} Mass-weighted galactocentric radial velocity ($v_{\rm rad}$) PDFs of the same $50$ pc tracked gas in {\tt h219612} before ($-1.0$ Myr, thick blue) and after ($0.6 - 19.2$ Myr, coloured) the first SN, split into cool/warm ($T < 10^{4.5}$ K, dashed) and hot ($T \ge 10^{4.5}$ K, solid) components. Because $v_{\rm rad}$ is measured relative to the galaxy centre rather than the off-centre SN site, SNe produce both outward ($v_{\rm rad} > 0$) and inward ($v_{\rm rad} < 0$) wings; hot gas accelerates past $500\,\mathrm{km\,s^{-1}}$, whereas cool/warm gas develops a modest $v_{\rm rad} > 100\,\mathrm{km\,s^{-1}}$ tail after $\gtrsim 10$ Myr. \textbf{Bottom panel:} Evolution of the $90^{\rm th}$-percentile galactocentric radial velocity ($v_{\rm 90th}$) for tracked hot ($T > 10^{4.5}$ K, left) and cool ($T < 2000$ K, right) gas across our VESTRAL galaxies after their first SN explosions (open markers at $v_{\rm rad} = 0$ indicate no gas in that phase). In all cases, hot gas reaches several $100\,\mathrm{km\,s^{-1}}$, up to $\sim 10\times$ faster than cool gas.}
  \label{fig:first_sn_vel}
\end{figure*}

Together, our two estimates bracket the true fraction of resolved SNe. 
For SNe within $0.25\,\RTWOC$, this fraction spans $87 - 100$~per cent at {\tt L16}, $56 - 75$~per cent at {\tt L15}, and $7-49$~per cent at {\tt L14} (not used in this paper). Across the $\simeq 1.57\times 10^{6}$ SNe hosted by our nine analysed galaxies down to $z = 5.5$ (Table~\ref{table:GalSample}), this corresponds to roughly $4\times 9^{5} - 1\times 10^{6}$ individual resolved SNe ($\approx 6\times 10^{4} - 8\times 10^{4}$ at $3\,\MSUN$ {\tt L16} resolution alone), providing a large sample of resolved individual SNe in the cosmological context.


\begin{figure*}
  \centering
  \includegraphics[width=1\textwidth]{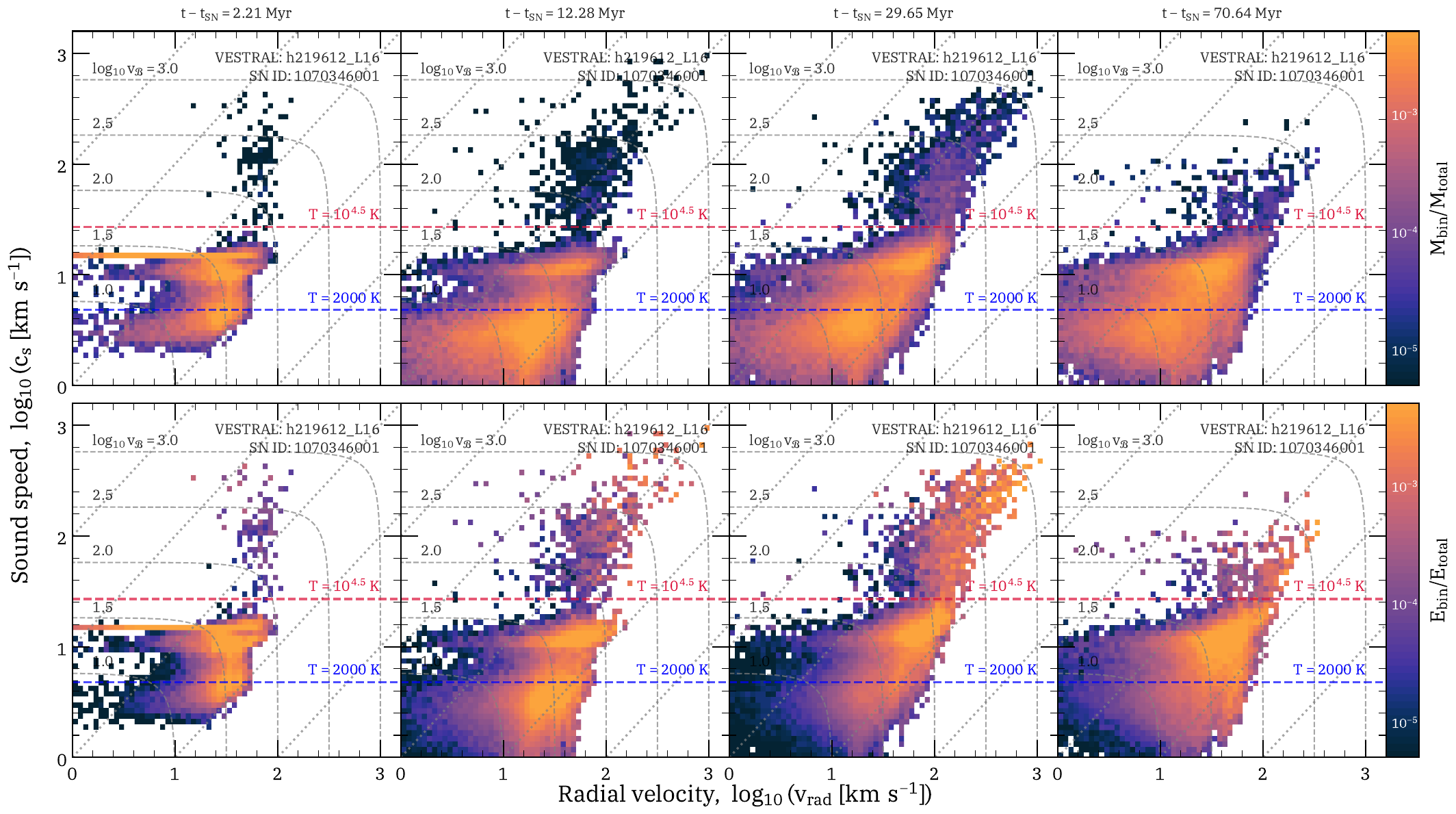}
  \caption{\textbf{Two-dimensional phase-space evolution of the outflowing ($v_{\rm rad} > 0$) gas around the first SN in {\tt h219612}.} 
  The top row colours pixels by fraction of the total tracked gas mass ($M_{\rm bin}/M_{\rm total}$), and the bottom row by fraction of the total tracked gas energy ($E_{\rm bin}/E_{\rm total}$, kinetic plus thermal). Columns show increasing time, i.e. about 2, 12, 30, and 71 Myr after the SN explosion. Dotted diagonal lines mark constant ratios of radial velocity to local sound speed ($v_{\rm rad}/c_{\rm s} = 10^{-2}-10$), and  grey dashed curves denote constant Bernoulli velocity ($v_{\mathcal{B}}$). Horizontal dashed lines indicate the cool-warm ($T = 2000$ K, blue) and warm-hot ($T = 10^{4.5}$ K, red) phase boundaries. While the majority of the tracked mass remains below $T = 10^{4.5}$ K at modest velocities, the energy budget during the expansion phase ($12-30$ Myr) is dominated by the tenuous hot phase before expansion, mixing, and cooling shift the gas to lower $c_{\rm s}$ at late times.
  }
  \label{fig:lagrangian_outflows_2D}
\end{figure*}

\subsection{The effects of the first SN explosion on the surrounding gas}
\label{sec:first_sn_effects}

How much of the gas around a SN becomes hot, and how fast does each phase move? Was the cool gas heated and then cooled, or simply pushed? To answer these questions, we follow the gas initially within 50 pc of each SN over time (Section~\ref{sec:tracers}). The value of 50 pc is close to the median $r_{\rm shell}$ across VESTRAL galaxies (Fig.~\ref{fig:SFRadius}, vertical red dashed line). It  encloses the whole Sedov-Taylor phase of SNe in gas denser than $\nh \approx 0.3\,\cc$, and the inner part of remnants in more diffuse gas. Here we focus on the first SN of each galaxy, and hence on the ISM of galaxies at $z\approx 8-17$ (Table~\ref{table:GalSample}), for reasons that will become progressively clear and that we summarize in Section~\ref{sec:whyfirst}.

\subsubsection{Heating of the gas around the first SN}
\label{sec:temperatures}
The top panel of Fig.~\ref{fig:first_sn_temp} shows the Lagrangian temperature evolution of the gas around the first SN of {\tt h219612}, selected just before the explosion. For continuity, we consider the same galaxy, and its first SN, shown in Fig.~\ref{fig:sn-time-evol}: we are at about $z\sim12$. The thick blue line shows the mass-weighted temperature histogram at the snapshot just before the SN, while the thin coloured lines show the histogram after the SNe. 

Before the SN, no hot gas ($T > 10^{4.5}$ K) is present in this region. Instead, most of the gas mass is in cool/cold phases, and experiences pre-SN stellar feedback. Gas above $10^{4.5}$\,K is absent at $0.6$ Myr after the SN, but appears rapidly by $2.3$ Myr, already reaching $T \sim 10^7$\,K.\footnote{The specific energy of the SNe i.e. total SN energy divided by total ejecta mass assuming a fully sampled IMF is $u_\mathrm{SN} \approx 9\times10^{49}\mathrm{erg}\,\MSUN^{-1}$, for our choices and typical metallicities \citep{Smith2027}. This corresponds to an approximate maximum temperature of $2\times10^8$\,K that SN can produce. Temperatures lower than that are caused by adiabatic expansion, mixing with ambient gas and radiative losses.} Even at late times, the vast majority of the gas remains in the cool and warm phases ($T < 10^{4.5}$\,K), with only $\sim 0.1 - 2$ per cent residing in the hot phase. Gas hotter than $10^7$\,K appears as more and more SNe explode in the vicinity:see the {\tt h219612} panel of Fig.~\ref{fig:sn-collage} (top left) , where we also indicate SNe in the last 5\,Myr relative to the snapshot.

The findings based on {\tt h219612} are consistent across all our galaxy sample. The bottom panel of Fig.~\ref{fig:first_sn_temp} shows the hot-gas mass fraction as a function of time since the first SN across our VESTRAL galaxies (see legend, with stellar masses at $z=5.5$. As in the top panel, we measure the hot-gas mass fraction by following the gas parcels initially located near the first SN of each galaxy. The empty white markers at the bottom of the plot indicate snapshots when the tracked gas contains no hot gas. 

Our main takeaway is that hot gas does not exist around the first SNe before they  explode, while the hot gas fraction rises rapidly thereafter\footnote{The galaxies h73172 and h31619 show hot gas before the first SN explosion, because another SN exploded nearby, but outside of our $0.25\RTWOC$ aperture.}, yet remains a small fraction of the tracked gas overall ($\lesssim 2$ per cent by mass across our galaxy sample).

\subsubsection{Motions of the gas around the first SN}
\label{sec:velocities}
For the same galaxy and SN of Fig.~\ref{fig:first_sn_temp},  the top panel of Fig.~\ref{fig:first_sn_vel} shows the evolution of the radial velocities, relative to the galaxy center, of the tracked hot ($T \geq 10^{4.5}$ K, solid curves) and cool-warm ($T < 10^{4.5}$ K, dashed) gas.  The thick blue curve shows the mass-weighted radial-velocities at the snapshot just before the SNe (only dashed, as there is no hot gas before the explosion), while the thin coloured curves show the values after the SN (both histograms normalised to the mass of the gas being tracked). 

The simulations predict a broader distribution for the hot phase than for the cooler phase, and that the hot gas reaches the highest velocities ($ > 500~{\rm km~s^{-1}}$) within $t \gtrsim 10$ Myr. Although the cool gas moves slower overall, it develops a significant, non-negligible high-velocity tail ($v_{\rm rad} > 100~{\rm km~s^{-1}}$) after a delay of a few Myr. Because the cool phase contains orders of magnitude more mass than the hot phase, this high-velocity tail represents a potentially observable reservoir of cool outflows. This confirms that the majority of the gas mass initially surrounding the SN site remains in the cooler phases even while being successfully ejected, which is in agreement with previous theoretical studies \citep[see e.g.][]{kim_numerical_2018}.

The bottom panels of Fig.~\ref{fig:first_sn_vel} extend these findings to all our VESTRAL galaxies, by showing the $90^{\rm th}$ percentile velocity of the hot (left) and cool phases (right) around the first SNe as a function of time since the explosion, followed in the same Lagrangian manner and relative to the central galaxy. The white empty markers at $v=0~{\rm km~s^{-1}}$ indicate that there is no gas in the given phase.

The simulations predict that the hot gas phase, which  appears immediately after the SN explosion (see also Fig.~\ref{fig:first_sn_temp}),  moves at up to a few $100 ~ {\rm km~s^ {-1}}$ (often exceeding $v_{\rm 200c}$ of the halo). In contrast the cool phase reaches its plateau ($v_{\rm 90th} \approx 10 - 50~{\rm km~s^{-1}}$) within $\lesssim 3$ Myr. The simulations also predict that the cool phase moves $\sim 5-10\times$ slower compared to the hot gas. One outlier in the cool-gas panel is {\tt h31619}, whose $90^{\rm th}$-percentile radial velocity remains negative across much of the tracked window: in this run, the first SN inside $0.25\,\RTWOC$ explodes within an infalling substructure moving toward the central galaxy, biasing galactocentric $v_{\rm rad}$ inward.\footnote{Brief negative dips (notably in {\tt h23908} around $t - t_{\rm SN} \approx 20$ Myr) arise from transient \textsc{SubLink} halo-centre switching during early mergers, whereas persistent negative $v_{\rm 90th}$ in {\tt h31619} occurs because its first SN within $0.25\,\RTWOC$ explodes inside an infalling substructure moving toward the main galaxy.}

\begin{figure*}
  \centering
  \includegraphics[width=0.46\textwidth]{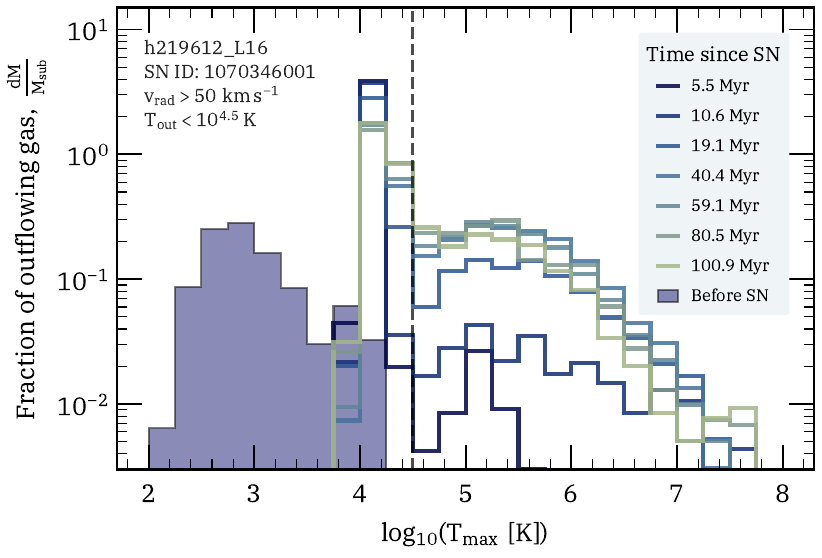}\hfill
  \includegraphics[width=0.46\textwidth]{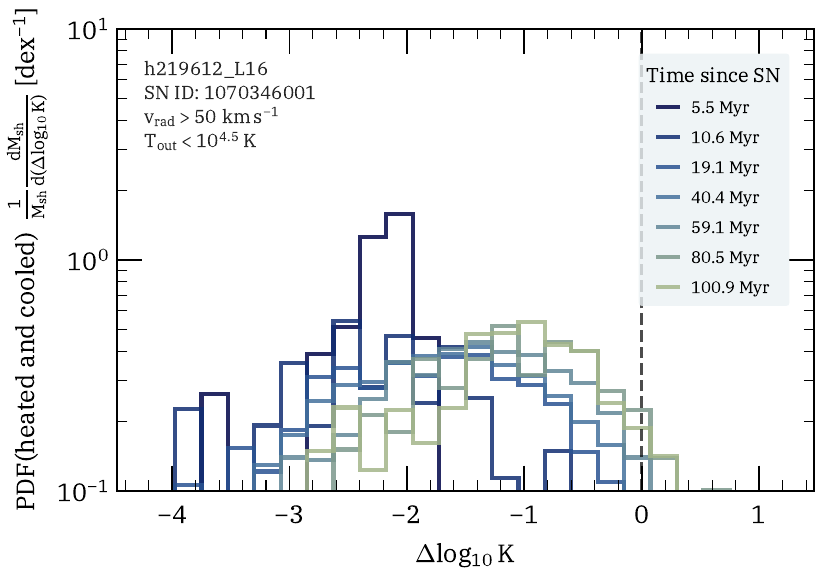}
  \caption{\textbf{The cool and warm outflowing gas around the first SN is first warmed to $\gtrsim 10^4$\,K, and an increasing fraction of it is heated above $10^{4.5}$\,K and then cools radiatively.} We show the thermal history of the gas around the first SN in {\tt h219612}. 
    \textbf{Left:} For the cool and warm outflowing gas ($T_{\rm out} < 10^{4.5}$\,K, with $T_{\rm out}$ its current temperature, and $v_{\rm rad} > 50\,\mathrm{km\,s^{-1}}$), we show the mass-weighted distribution of the maximum temperature $T_{\max}$ reached since the SN, at different times after the explosion ($t - t_{\rm SN} = 5.5-100.9$\,Myr, coloured steps). We compare it with the temperature distribution of the gas around the SN just before the explosion (purple histogram). The vertical dashed line at $T_{\max} = 10^{4.5}$\,K separates gas never heated above this temperature (left) from gas heated above it and subsequently cooled (right). 
    \textbf{Right:} For the heated-and-cooled subset of the left panel ($T_{\max} \geq 10^{4.5}$\,K), we show the distribution of the change in specific entropy, $\Delta\log_{10} K \equiv \Delta\log_{10}(u_{\rm therm}/\rho^{2/3})$, between the time of $T_{\max}$ and the time of measurement. The vertical dashed line at $\Delta\log_{10} K = 0$ marks purely adiabatic evolution: the entropy losses indicate that this gas has cooled non-adiabatically (radiatively or by mixing).}
  \label{fig:lagrangian_history}
\end{figure*}

\subsubsection{The origin and thermal history of the outflowing gas}
\label{sec:origins}

Fig.~\ref{fig:lagrangian_outflows_2D} shows two-dimensional histograms in the $(v_{\rm rad}, \cs)$ plane, for the gas around the first SN of the galaxy {\tt h219612} (same event as Figs.~\ref{fig:sn-time-evol}, \ref{fig:first_sn_temp}, and \ref{fig:first_sn_vel}), as it evolves over four epochs (from left to right). Here we focus on the outflowing subset of this gas ($v_{\rm rad} > 0$)\footnote{Because $v_{\rm rad}$ is measured relative to the galaxy centre rather than to the SN site, the $v_{\rm rad} > 0$ selection includes the side of the remnant that expands outwards, together with the bulk motion of the region hosting the SN, and excludes the side of the remnant expanding towards the galaxy centre. It thus traces gas moving away from the galaxy centre, irrespective of whether it eventually leaves the galaxy.}. The top row shows the fraction of total tracked mass in each bin ($M_{\rm bin}/M_{\rm total}$), while the bottom row shows the fraction of total tracked energy ($E_{\rm bin}/E_{\rm total}$, summing kinetic and internal thermal contributions, $\tfrac{1}{2}m|\mathbf{v}|^2 + m u_{\rm therm}$). To guide physical interpretation, we overlay: (i) lines of constant $v_{\rm rad}/c_{\rm s}$ (dotted; for an ideal monatomic gas with $\gamma = 5/3$ and $c_{\rm s} = \sqrt{\gamma(\gamma - 1)u_{\rm therm}}$, this ratio directly measures the balance between radial kinetic and internal thermal energy via $e_{\rm kin,rad}/u_{\rm therm} = \tfrac{5}{9}(v_{\rm rad}/c_{\rm s})^2$), (ii)
contours of constant Bernoulli velocity $v_{\mathcal{B}} = \left(v_{\rm rad}^2 + \frac{2}{\gamma - 1}\cs^2\right)^{1/2}$ (dashed grey; the speed gas would reach if all of its thermal energy and pressure support were converted into outward motion), (iii) and the cool-warm ($T = 2000$ K) and warm-hot ($T = 10^{4.5}$ K) boundaries.

Already $\sim2$\,Myr after the explosion (left most panels of Fig.~\ref{fig:lagrangian_outflows_2D}), a small amount of gas has been shock-heated above $10^{4.5}$ K ($\log_{10} c_{\rm s} \gtrsim 1.5$), but still moving at modest velocities ($v_{\rm rad} \lesssim 100\,\mathrm{km\,s^{-1}}$). Within the following $10-30$ Myr (two middle columns), as further SNe explode nearby, the hot gas is accelerated to $v_{\rm rad} \sim 300 - 800\,\mathrm{km\,s^{-1}}$, while remaining close to $v_{\rm rad} \approx c_{\rm s}$, i.e. with comparable kinetic and thermal energies. The cooler gas ($T < 10^{4.5}$ K) is accelerated much less, to $\lesssim 50 - 100\,\mathrm{km\,s^{-1}}$.Throughout this phase, nearly all the tracked mass is below $10^{4.5}$ K (top row), while most of the tracked energy is in the hot gas \citep[bottom row; see][]{kim_2018,kim_first_2020,steinwandel_structure_2024}. About $70$ Myr after the SN, once SN activity in its surrounding has stopped, the hottest gas has disappeared, and the outflowing gas has lower sound speeds while still moving outward at $v_{\rm rad} \sim 30 - 250\,\mathrm{km\,s^{-1}}$. 

Now, distributions at different times cannot tell whether the fast cool gas was pushed without heating, or heated and then cooled. We therefore follow its thermal history, again for the first SN in {\tt h219612}. At each time after the explosion, we select the cool and warm gas ($T_{\rm out} < 10^{4.5}$ K) that moves out at $v_{\rm rad} > 50\,\mathrm{km\,s^{-1}}$, and show in the left panel of Fig.~\ref{fig:lagrangian_history} the mass-weighted distribution of the maximum temperature $T_{\max}$ it has reached since detonation. We compare it with the temperature distribution of the gas around the SN just before the explosion (purple histogram). 

\begin{figure}
    \centering
    \includegraphics[width=0.9\linewidth]{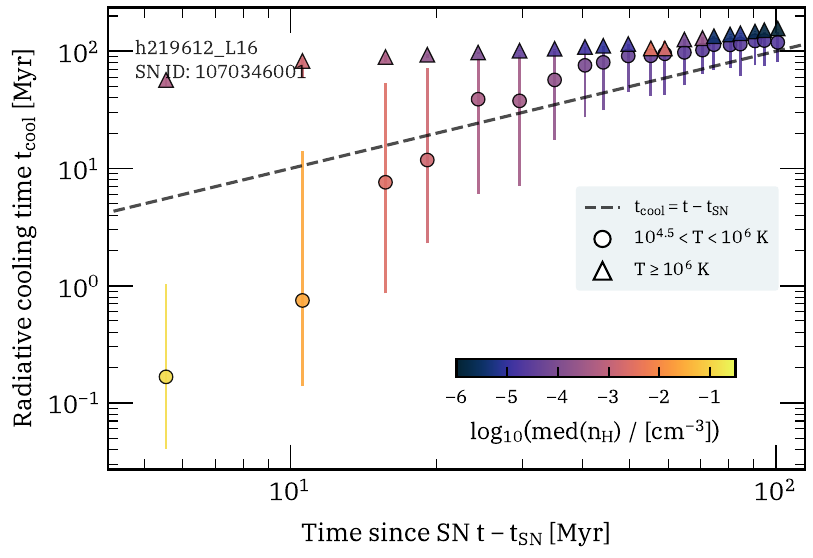}
    \caption{\textbf{Around the first SN, warm-hot gas cools rapidly during the first $\sim25$\,Myr and slowly afterwards, whereas hot gas cools slowly at all times.}
     We show the mass-weighted median radiative cooling time of the gas around the first SN in {\tt h219612} (error bars for the 16th-84th percentiles), for warm-hot gas ($10^{4.5} < T < 10^{6}$ K, circles) and hot gas ($T > 10^{6}$ K, triangles), as a function of time since the SN; the dashed line marks $t_{\rm cool} = t - t_{\rm SN}$. The markers are coloured by the median density at each time.}
    \label{fig:lagrangian_tcool}
\end{figure}

None of the cool and warm outflowing gas has remained cold: almost all of it has $T_{\max} \gtrsim 10^{3.7}$ K, i.e. it has been heated to at least $\sim 10^{4}$ K since the SN, by photoionization or by relatively slow shocks. Within the first 10 Myr after the SN, almost all of the cool and warm outflowing gas was never heated above $10^{4.5}$ K at any snapshot: $99$ and $94$ per cent at $5.5$ and $10.6$ Myr. At later times, however, this fraction drops to $51 - 67$ per cent at $40 - 100$ Myr after the SN, with the rest having been heated above $10^{4.5}$ K and later cooled. This heated-and-cooled fraction grows from $6$ per cent at $10$ Myr to $42$ per cent at $40$ Myr, then stays roughly constant.\footnote{$T_{\max}$ is sampled at snapshots ($\Delta t \approx 2-4$\,Myr), so we miss gas that is heated and cools again between two snapshots, and count it as never heated above $10^{4.5}$\,K. As warm-hot gas $5 - 10$ Myr after the SN has $t_{\rm cool} \lesssim 0.2 - 1$ Myr (Fig.~\ref{fig:lagrangian_tcool}), this is likely. Our never-heated fractions should therefore be considered as upper limits, while the heated-and-cooled fractions lower limits.}

Did the heated-and-cooled gas cool adiabatically, i.e. simply by expanding? In the right panel of Fig.~\ref{fig:lagrangian_history}, we show the distribution of the change in $\log_{10} K$ for this gas, between the time it reached $T_{\max}$ and the time of measurement. Adiabatic expansion conserves specific entropy ($\Delta\log_{10} K = 0$, vertical dashed line). Instead, the plot shows, the entropy drops strongly with increasing time, far from the adiabatic value; the same holds for the first SNe of all our galaxies (not shown). The heated-and-cooled gas has thus cooled non-adiabatically, either radiatively or by mixing with cooler gas. 

And finally, can radiative cooling account for these entropy losses within the time available, and can the hot gas cool at all? Fig.~\ref{fig:lagrangian_tcool} compares the radiative cooling times\footnote{Calculated in post-processing using Grackle, including primordial and metal-line cooling and Compton cooling off the CMB.} of the warm-hot ($10^{4.5} < T < 10^6$\,K, circles) and hot ($T > 10^6$\,K, triangles) gas around the first SN in {\tt h219612} with the time elapsed since the explosion (dashed line), with marker colours indicating the gas density. Two regimes emerge. First, the warm-hot gas cools quickly. During the initial $\sim 20$ Myr, while the outflows are still dense, their median cooling times are well below the time since the SN, with $16^{\rm th}$ percentiles below $1$ Myr. This supports radiative cooling near the peak of the cooling curve as the origin of the heated and cooled gas \citep{Thompson2016,kocjan_2026}. After $\approx 25 - 30$ Myr, the median cooling time exceeds the time since the SN ($\approx 40 - 120$ Myr), so radiative cooling slows. The rise is caused by falling density, not rising temperature. The median density drops by roughly two orders of magnitude between $5$\,Myr and $20$\,Myr, then again by a factor of one hundred by $100$\,Myr, as dense gas cools below $10^{4.5}$\,K, while the rest expands.

Second, the hot ($T > 10^{6}$\,K) gas cools slowly at all times: $t_{\rm cool} \approx 60 - 150$ Myr in {\tt h219612} and $\sim 20 - 470$ Myr across our galaxy sample, capped at low density by Compton cooling, $t_{\rm Comp} \propto (1+z)^{-4}$. As a result, in most galaxies, this hot gas cannot cool radiatively. Its drop in $c_{\rm s}$ within $70$ Myr after the SN (Fig.~\ref{fig:lagrangian_outflows_2D}) must come from expansion, mixing or Compton cooling, which we cannot separate. The only exception is {\tt h23908}, whose first SN explodes the earliest, at $z_{\rm SN,0} = 17.3$. At this redshift, Compton cooling off the CMB is fast enough for the hot gas to cool within $\sim25$\,Myr of the SN.

\subsubsection{Summary, and why the first SN}
\label{sec:whyfirst}

In summary, around the first SN of each galaxy, a hot phase appears within a few Myr where none existed before, but it holds at most $\sim2$ per cent of the gas mass (Section~\ref{sec:temperatures}). It moves at a few hundred ${\rm km~s^ {-1}}$, $5-10$ times faster than the cool gas, and carries most of the energy (Sections~\ref{sec:velocities} and \ref{sec:origins}). None of the cool and warm outflowing gas remains cold and all of it is heated up to at least $10^{4}$\,K. Within the first $\sim10$\,Myr after the SN, almost none of it is heated above $10^{4.5}$\,K, whereas at later times about half of it has been through a hot phase ($T>10^{4.5}$\,K) and has then cooled radiatively. Gas above $10^6$\,K instead remains radiatively inefficient in most galaxies.

While Figs~\ref{fig:first_sn_temp}--\ref{fig:lagrangian_tcool} focus on {\tt h219612} for brevity, the  picture just summarized is not specific to it: the hot-gas fractions and velocities hold across the first SNe of all our VESTRAL galaxies (Figs~\ref{fig:first_sn_temp} and \ref{fig:first_sn_vel}), and we have verified that the same applies to the thermal history of the cool and warm outflowing gas (not shown).

These results are based on a simple setting: before the first SN, the surrounding gas contains no hot phase and has not yet been stirred or pushed by previous explosions. This is not the case for later SNe. As galaxies assemble, SNe become increasingly clustered (Section~\ref{sec:sn_clustering}) and more than half of them explode in diffuse gas already cleared by pre-SN feedback and earlier SNe (Section~\ref{sec:resolvedSNe}). Around a later SN, the gas therefore already contains hot, fast-moving gas, and the imprint of the new explosion blends with that of its predecessors -- as is already the case for the first SN of {\tt h73172} and {\tt h31619}, whose surroundings had been heated by a nearby SN just outside our aperture. Even the first SN is soon followed by others nearby (Figs~\ref{fig:sn-time-evol} and \ref{fig:first_sn_temp}): it is the first in a pristine environment, rather than an isolated one. In the next Section, we turn instead to a stack of SN clusters across cosmic time, in an evolved ISM, full of cavities carved by earlier SNe and, at times, disrupted as a whole by feedback and mergers \citep[see][]{Anirudh2027_disc}.

\begin{figure*}
  \centering
  \includegraphics[width=1\textwidth]{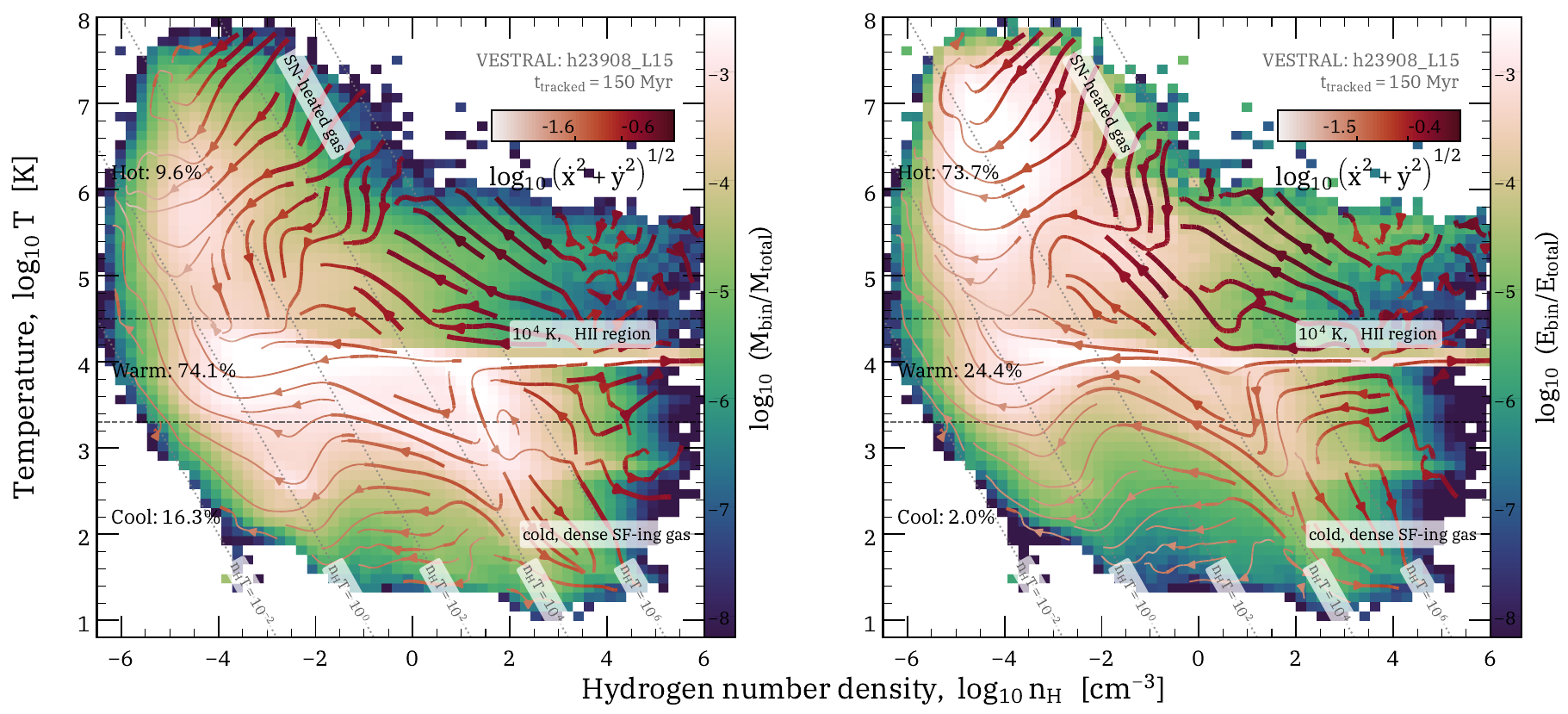}
  \caption[]{\textbf{Most of the mass of the gas around SNe is in cool and warm gas, whereas most of its energy is in hot gas, which cools back to $\sim10^4$\,K only slowly.} 
    We show the pooled Lagrangian phase-space occupancy and mean drift field of the gas around a random sample of SN clusters in the galaxy {\tt h23908}, across all cosmic epochs, followed for 150 Myr in the $(\log_{10} n_{\rm H}, \log_{10} T)$ plane (Section~\ref{sec:tracers}).
    Pixels with fewer than ten tracer intervals are masked. Background colour maps show the pooled fraction of tracked mass ($M_{\rm bin}/M_{\rm total}$, \textbf{left}) and total energy ($E_{\rm bin}/E_{\rm total}$, kinetic plus thermal, \textbf{right}). Streamlines follow the mass- or energy-weighted average rate of change in each bin, with both colour and line thickness showing the speed in $\mathrm{dex\,Myr^{-1}}$. Horizontal dashed lines mark $T = 2\times 10^{3}$ K and $10^{4.5}$ K; diagonal dotted lines mark constant pressure $\nh T$. Percentages give the mass and energy fractions in each phase. When different tracers move in different directions, their motions partly cancel, so streamlines here show only the net drift\footnotemark{} (see Section~\ref{sec:phasespace_flow}).
  }
  \label{fig:pooled_flow}
\end{figure*}

\subsection{Lagrangian phase-space evolution of the gas around SNe}
\label{sec:phasespace_flow}

Around later SNe, the gas belongs to an ISM that is already evolved, enriched and porous. To capture this regime, in Fig.~\ref{fig:pooled_flow} we stack the gas around a random sample of SN clusters in the galaxy {\tt h23908} across cosmic time, and follow it for 150 Myr in the density-temperature plane (Section~\ref{sec:tracers}). Unlike in Section~\ref{sec:origins}, we keep all the gas around the SNe, not only the outflowing gas, and hence also gas falling back and collapsing towards star-forming densities. 

The background maps (weighted by mass and energy on the left and right, respectively) loosely resemble the $(n_{\rm H}, T)$ phase-space diagram of a whole galaxy \citep[see][]{Nelson2027a}, as expected since random SN sites sample the full range of ISM environments over several dynamical times of these galaxies. However, many features are emphasised (relative to the full gas distribution) due to the selection and temporal stacking  of Lagrangian tracers around the sites of SN clusters, specifically.

As around the first SN, most of the mass is in cool and warm gas (16 and 74 per cent). On the other hand, most of the energy is in hot gas (74 per cent, for only 10 per cent of the mass). The hot mass fraction is several times higher than around the first SN (Fig.~\ref{fig:first_sn_temp}), partly because later SNe often explode inside cavities cleared by earlier ones \citep{yadav_how_2017}, and partly because, over 150 Myr, the gas can be reheated by subsequent SNe.

The streamlines of Fig.~\ref{fig:pooled_flow} (see Section~\ref{sec:tracers} for details) show how gas moves between phases, and e.g. how heated gas returns to the cooler ISM. Hot gas is mostly fed from gas that photoionization and earlier feedback had already brought to $T \simeq 10^{4}$ K, reaching $T \sim 10^{7 - 8}$ K at low densities ($\nh \lesssim 10^{-2}\,\cc$) after SN heating and expansion. In the diffuse hot phase ($\nh \sim 10^{-5} - 10^{-3}\,\cc$), the streamlines bend downward and, below $T \sim 10^{5.5}$ K, curve across the cooling-curve peak at $T \sim 10^{4.5 - 5.3}$ K \citep{kocjan_2026}. Almost all settle in the diffuse $\sim10^4$\,K phase, rather than cooling further -- whether through expansion, radiative or Compton cooling, or mixing, which we cannot separate.
There, photoheating by the UV background and nearby stars holds the gas near $10^4$\,K: to become cool again, the gas must first be compressed to $\nh \gtrsim 1 - 10\,\cc$, where self-shielding, metal-line cooling, and $\mathrm{H_2}$ become increasingly important to cool it below $2\times 10^{3}$ K \citep{Wolfire2003,Hu2016}.

Below $10^{4}$\,K, the evolution depends strongly on density. At high densities ($\nh \gtrsim 10 - 10^{2}\,\cc$), self-gravity drives gas into the cold, star-forming region ($T \lesssim 100 - 300$\,K, $\nh \sim 10^{2} - 10^{5}\,\cc$; see also \citealt{Appel2023}), while at $\nh \gtrsim 10^{3}\,\cc$ upward streamlines trace dense birth clouds being photoionised back to $10^{4}$\,K before SNe explode. A substantial fraction of gas initially within HII regions is compressed into the shell of the SN remnant, leading to an apparent extension of the $10^4\,\mathrm{K}$ branch to very high densities. At lower densities ($\nh \lesssim 1\,\cc$), most swept-up cool gas moves diagonally towards the upper left and $10^{4}$\,K due to expansion and increased photoheating. A small subset expands faster than radiative heating can act, cooling adiabatically ($T \propto \nh^{2/3}$) towards $\nh \sim 10^{-5} - 10^{-3}\,\cc$ and the radiative cooling floor near the CMB temperature, before heating again due to the UVB.
\footnotetext{For example, if we consider the trajectories of individual Lagrangian tracers that are initially in the diffuse hot phase, we see that before strong heating, they cycle between cool/warm phases and the $\sim 10^4$\,K photoionized phase (not shown). After being heated by the SN explosion, tracers move diagonally up and left, producing the clear diagonal band of SN-heated gas. This combines fast, isochoric thermal injection and initial expansion. Subsequently, over the next few Myr, tracers cool back to the photoionized band, and do not directly become cold ($T < 10^{3}$ K) gas. If, instead, we select low-density tracers in this cool regime, we find that individual trajectories are strongly non-monotonic, rapidly cycling between cool and $\sim 10^4$\,K states. When we then average these paths within a bin, motions in opposite directions largely cancel, leaving only a residual net drift visible. As a result, this should not be misinterpreted as the evolutionary pathway of an individual parcel of gas.}

These streamlines trace the mean drift of the gas, smoothed by our snapshot cadence and cumulated over several cycles of star formation and SN feedback (Section~\ref{sec:tracers}), rather than the path of individual gas parcels. A consequence is that, for example, trajectories that would in reality be first sharply vertical and then horizontal, i.e. heating followed by rapid expansion, instead produce diagonal features.

Despite these caveats, the main takeaway from the phase-space diagram in Fig.~\ref{fig:pooled_flow} is an energy-dominated evolution that allows hot gas to vent as well as to cool back into the warm medium. This reservoir couples to the dense star-forming gas at high density. Overall, the gas around SNe cycles between phases on two timescales: dense gas is photoionized, disrupted and cools within a few Myr, whereas diffuse hot gas evolves over tens of Myr, settles at $\sim10^4$\,K, and returns to the cold phase only after being compressed again.

\subsection{A first look at the galaxy-wide response to SNe}
\label{sec:galaxy_wide}
\begin{figure*}
  \centering
  \includegraphics[width=0.85\textwidth]{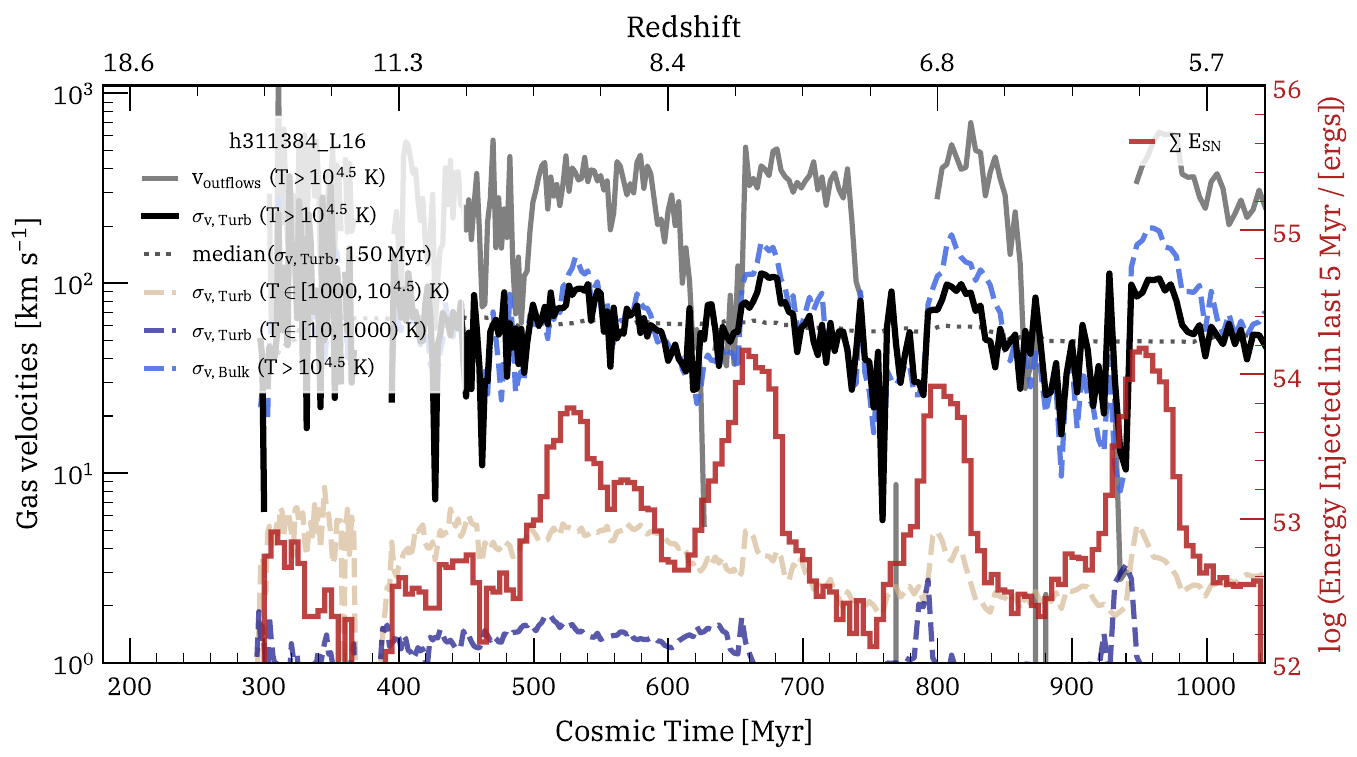}
  \includegraphics[width=0.85\textwidth]{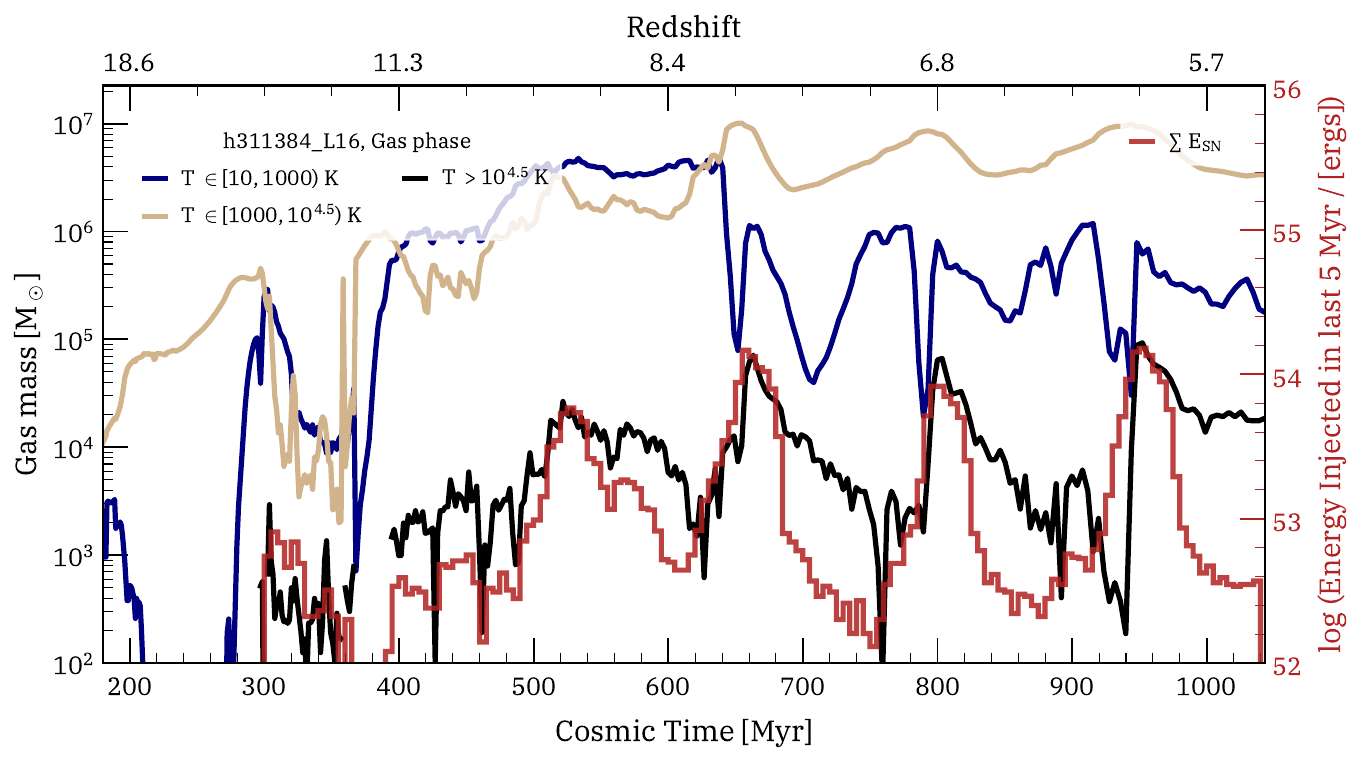}
  \caption{\textbf{During each SN burst, the hot gas mass and velocity dispersion rise and the cold gas mass drops, across the galaxy as a whole.} We show galaxy-wide multiphase kinematic and mass response to SN feedback in the galaxy {\tt h311384}. 
    \textbf{Top panel:} Time evolution of the local velocity dispersion $\sigma_{v,{\rm Turb}}$ for the hot ($T > 10^{4.5}$\,K, black; the dotted grey line shows its 150 Myr running median), warm ($10^3 \leq T < 10^{4.5}$\,K, tan), and cold ($10 \leq T < 10^3$\,K, dark blue) phases, alongside the bulk velocity dispersion $\sigma_{v,{\rm Bulk}}$ of the hot phase (light blue) and its 95th-percentile radial velocity $v_{\rm outflows}$ at $0.25\,\RTWOC$ (grey; left $y$-axis). The red curve (right $y$-axis) shows the SN energy $\sum E_{\rm SN}$ injected within $0.25\,\RTWOC$ in the preceding 5 Myr. 
    \textbf{Bottom panel:} Gas mass within $0.25\,\RTWOC$ in the cold (dark blue), warm (tan), and hot (black) phases (left $y$-axis), compared with $\sum E_{\rm SN}$ (right $y$-axis). The gas masses of the other galaxies in our sample are shown in Appendix~\ref{app:sample}.}
  \label{fig:gal_vel_phases}
\end{figure*}

SNe affect not only the gas around each explosion, but also the galaxy as a whole, already in the first billion years of cosmic history. 
In Fig.~\ref{fig:gal_vel_phases} we show, for {\tt h311384}, a low-mass galaxy with four well-separated starbursts, how the velocities (top) and mass (bottom) of the gas within $0.25\,\RTWOC$ evolve together with the SN energy injection rate.

The top panel shows the local velocity dispersion, $\sigma_{v,{\rm Turb}}$, of the cold ($10 \leq T < 10^3$\,K), warm ($10^3 \leq T < 10^{4.5}$\,K) and hot ($T > 10^{4.5}$\,K) gas, i.e. the dispersion of gas velocities relative to the mass-weighted mean velocity of their $k=30$ nearest neighbours (Section~\ref{sec:defs}).\footnote{Although we label this quantity $\sigma_{v,{\rm Turb}}$, we do not interpret it as a direct measurement of turbulence: velocity dispersions can arise from a variety of sources across different spatial scales \citep{Saha_2026}.} For the hot gas, we also show the dispersion of the bulk velocities, $\sigma_{v,{\rm Bulk}}$, and the 95th-percentile radial velocity at $0.25\,\RTWOC$, which we label $v_{\rm outflows}$ \citep[see][for a detailed overview of galactic outflows in VESTRAL]{Smith2027}.

The simulation predicts that the local velocity dispersion increases with temperature, from  $1 - 5\,\mathrm{km\,s^{-1}}$ in cold gas and $2 -11\,\mathrm{km\,s^{-1}}$ in warm gas to $30 - 150\,\mathrm{km\,s^{-1}}$ in hot gas. Part of this ordering is physical, since SNe put their energy into the hot gas. Part of it reflects the different scales sampled, since $30$ neighbours span $\sim 0.5 - 2$ pc in dense cold gas but $\sim 30 - 150$ pc in diffuse hot gas. 

During the major starbursts (e.g. at $t \approx 530$, 660, 800 and 955 Myr), the bulk velocity dispersion of the hot gas rises to $\sim150-450\,\mathrm{km\,s^{-1}}$, two to three times its local dispersion: the width of the hot-gas velocity distribution is then set mainly by the large-scale expansion of the outflows. Similar trends are present across our galaxy sample.

To quantify the timing of these responses, we cross-correlate the SN energy injection rate with the local velocity dispersion of each phase, after subtracting a 150 Myr running median from both, so that the correlation captures individual bursts rather than long-term galaxy growth (Table~\ref{tab:vdisp_xcorr}). 
Across the sample, excursions of $\svt$ above its running median are brief. They are shortest in the hot phase, with a median duration of $t_{\rm burst} = 9$ Myr (ranging from $7 - 12$\,Myr, galaxy to galaxy), compared with $14$ Myr ($9 - 17$ Myr) in cold gas and $19$\,Myr ($8 - 37$\,Myr) in warm gas. Relative to SN energy injection, all three gas phases show a similar sequence of behaviour.

Across our galaxies, the three phases respond in a consistent order. The cold-gas velocity dispersion peaks before the SNe (median lag of $-8$\,Myr), consistent with gas being stirred by gravitational collapse and pre-SN feedback during the lifetimes of massive stars. The warm-gas dispersion follows the SN energy injection almost instantaneously (median lag of 0\,Myr, within $\pm2$\,Myr in seven of the nine galaxies). Warm gas has the strongest correlation of any phase, likely because it includes both photoionized regions and swept-up denser gas. Finally, the hot-gas dispersion peaks $\sim10$\,Myr after the SNe, as clustered SNe inflate bubbles that drive bulk motions at $v_{\rm outflows} \sim 300-900\,\mathrm{km\,s^{-1}}$. 

There are two exceptions to the observed trends in Table~\ref{tab:vdisp_xcorr}. First, in {\tt h31619} the cold-phase correlation is very weak ($r_{\rm peak} = 0.13$) and hits our $-30$\,Myr limit. If we exclude this galaxy, the cold-phase sample median is nearly unchanged ($\Delta t_{\rm lag} = -7$ Myr). Second, {\tt h844537} is our lowest-mass dwarf and undergoes essentially a single starburst, with only three hot-phase excursions above the running median. In addition, we note that the simulation snapshot spacing increases with cosmic time—from $\Delta t_{\rm snap} \approx 2$ Myr during early bursts ($z \gtrsim 10$) to $\sim 4$ Myr toward $z = 5.5$ ($t \gtrsim 700$ Myr). Given our $5$ Myr SN energy bins, this prevents us from seeing potentially short time-scale velocity dispersion spikes, and limits the precision of our time lag measurements. With this analysis, we cannot analyse correlations that occur on time-scales shorter than the snapshot cadence.

{\renewcommand{\arraystretch}{1.2}
    \setlength{\tabcolsep}{3.8pt}
    \begin{table}
      \centering
      \footnotesize
      \begin{tabular}{l|rr|rr|rr}
        \hline\hline
        Galaxy & \multicolumn{2}{c|}{Cold} & \multicolumn{2}{c|}{Warm} & \multicolumn{2}{c}{Hot} \\
        ({\tt haloID}) & $\Delta t_{\rm lag}$ & $r_{\rm peak}$ & $\Delta t_{\rm lag}$ & $r_{\rm peak}$ & $\Delta t_{\rm lag}$ & $r_{\rm peak}$ \\
        \hline
        {\tt h23908}              & $-20$   & $0.23$ & $+6$ & $0.51$ & $+10$ & $0.76$ \\
        {\tt h73172}              & $-6$    & $0.55$ & $0$  & $0.77$ & $+8$  & $0.48$ \\
        {\tt h15581}              & $-6$    & $0.41$ & $0$  & $0.47$ & $+12$ & $0.27$ \\
        {\tt h31619}              & $(-30)$ & $0.13$ & $0$  & $0.59$ & $+10$ & $0.63$ \\
        {\tt h219612}             & $-18$   & $0.22$ & $-6$ & $0.42$ & $+6$  & $0.51$ \\
        {\tt h311384}             & $-8$    & $0.45$ & $+2$ & $0.80$ & $+10$ & $0.66$ \\
        {\tt h539722}             & $-4$    & $0.35$ & $0$  & $0.68$ & $0$   & $0.67$ \\
        {\tt h446076}             & $-10$   & $0.31$ & $+2$ & $0.68$ & $0$   & $0.56$ \\
        {\tt h844537}             & $-2$    & $0.67$ & $-2$ & $0.72$ & $+12$ & $0.72$ \\
        \hline
        Median                        & $-8$    & $0.35$ & $0$  & $0.68$ & $+10$ & $0.63$ \\
        $t_{\rm burst}$ [Myr]         & \multicolumn{2}{c|}{$14\;[9\text{-}17]$}  & \multicolumn{2}{c|}{$19\;[8\text{-}37]$}  & \multicolumn{2}{c}{$9\;[7\text{-}12]$}  \\
        \hline
      \end{tabular}
      \caption{\textbf{Cross-correlation timing between SN energy injection ($\log_{10}\sum E_{\rm SN}$ in $5$ Myr bins) and local
        velocity dispersion ($\ln\svt$).} We consider gas within $0.25\,\RTWOC$ of each galaxy in our VESTRAL sample, and subtract a $150$ Myr running median to isolate individual bursts.
        Galaxies are ordered by decreasing $z = 5.5$ stellar mass. For each phase we list the lag $\Delta t_{\rm lag}$ (Myr; negative means $\svt$ leading relative to $\sum E_{\rm SN}$, while positive means $\svt$ lags) and peak Pearson correlation $r_{\rm peak}$. Bottom rows report the sample medians of $\Delta t_{\rm lag}$ and $r_{\rm peak}$, and the [min-max] range of the median excursion duration $t_{\rm burst}$ of each galaxy, above the running median. In {\tt h31619} the cold-phase correlation is weak ($r_{\rm peak} = 0.13$) and hits our $-30$\,Myr limit (excluding it gives a cold median of $-7$ Myr and $r_{\rm peak} = 0.38$). In {\tt h844537} there is a single main starburst.}
      \label{tab:vdisp_xcorr}
\end{table}}

The gas masses and their relative fractions across our three temperature ranges tell a consistent story. After $t \approx 450$ Myr, the warm gas forms a steady reservoir of $10^{6} - 10^{7}\,\MSUN$. The cold gas mass drops by more than an order of magnitude during most major bursts (at $t \approx 300$, $650$, $800$, and $950$ Myr), as dense gas forms stars before feedback heats and disperses it. The hot gas mass rises during each burst and falls again as SN energy injection declines. Hot gas moving at $300 - 500\,\mathrm{km\,s^{-1}}$ crosses $0.25\,\RTWOC$ ($\sim 1 - 1.5$ kpc) in $\approx 2 - 5$ Myr, so it can leave the galaxy between bursts without cooling \citep[see ][for outflow rates across VESTRAL galaxies]{Smith2027}.

Similar trends are present across our sample (Appendix~\ref{app:sample}). A more complete analysis of the galaxy-wide response to SNe, including its dependence on galaxy mass and its observational signatures, is left to future work.

\section{Discussion}
\label{sec:discussion}

\subsection{Star-by-star feedback and ambient SN environments}

Recently, it has become possible to simulate galaxies with star-by-star models reaching $m_{\rm gas} \sim 1 - 20\,\MSUN$ baryon mass resolution. These include \textsc{LYRA} \citep{gutcke_2021,Gutcke2022,brown_lyra_2026}, \textsc{GRIFFIN} \citep{Hu2017,hu_2019,Steinwandel2020}, \textsc{INFERNO}/\textsc{EDGE} \citep{andersson_2023,Andersson2025,rey_2025}, \textsc{RIGEL} \citep{Deng2024}, \textsc{AEOS} \citep{Brauer2025}, \textsc{SIEGE} \citep{Calura2022,Calura2025}, and \textsc{SIRIUS} \citep{Hirai2025}. Their common goal is to resolve individual massive stars, and so also the gas environments within which individual supernovae explode.

In VESTRAL, we find that more than half of all SNe explode in diffuse gas (median $\sim 0.1~\cc$, see Fig.~\ref{fig:SN_ambient_density}), while our more massive galaxies also have a sub-dominant population of SNe that go off at higher ambient density ($\nh \sim 10^{2} - 10^{6}~\cc$) with $r_{\rm shell} \lesssim 3$~pc (Fig.~\ref{fig:SFRadius}). In isolated \textsc{LYRA} and \textsc{RIGEL} dwarfs, \citet{zhang_2026} show that this broad density spread separates SN feedback into two regimes that coarser simulations do not resolve. First, SNe in dense gas lose energy locally while disrupting star-forming clouds on $\sim$\,pc scales. On the other hand, SNe in more diffuse gas expand to large cooling radii and drive $\sim$\,kpc outflows. 

Both regimes appear in the streamline speeds (line thicknesses) of Fig.~\ref{fig:pooled_flow}, even though we stack across all explosion densities rather than splitting by host-cell $\nh$. At high densities ($\nh \gtrsim 10^{2}\,\cc$) and in dense warm-hot gas ($\nh \sim 10^{-2} - 1\,\cc$), thick, dark streamlines ($\gtrsim 0.1 - 1\,\mathrm{dex\,Myr^{-1}}$, or a few Myr per dex) trace rapid photoionisation, SN disruption, and cooling ($t_{\rm cool} \lesssim 1$~Myr in the first $\sim 20$~Myr; Figa~\ref{fig:lagrangian_history} and \ref{fig:lagrangian_tcool}). Conversely, in diffuse hot gas ($\nh \sim 10^{-5} - 10^{-3}\,\cc$), thin, pale streamlines ($\sim 10^{-2}\,\mathrm{dex\,Myr^{-1}}$, or several tens of Myr per dex) reflect slow cooling ($t_{\rm cool} > t_{\rm age}$), allowing hot gas to escape $0.25\,\RTWOC$ within $t_{\rm cross} \approx 2 - 5$~Myr (Fig.~\ref{fig:gal_vel_phases}).

\subsection{Multiphase winds and the origin of the cool outflowing gas}

Resolved ISM simulations generally find that cool gas carries most of the outflowing mass, while hot gas carries most of the energy. In \textsc{TIGRESS}, cool ($T \sim 10^{4}$ K) outflows carry $1 - 100$ times the star formation rate in mass. Hot ($T \gtrsim 10^{6}$ K) outflows carry only $\sim 10$ per cent of the star formation rate by mass, but $10 - 20$ per cent of the injected SN energy \citep{kim_first_2020}. In star-by-star \textsc{INFERNO} dwarfs, most mass is ejected in cold, slow gas ($T \lesssim 5\times 10^{4}$ K, $v < 100\,\mathrm{km\,s^{-1}}$), but most energy resides in hot, fast gas \citep[$T > 10^{6}$ K, $v > 100\,\mathrm{km\,s^{-1}}$;][]{andersson_2023}. However, in an LMC-mass galaxy at $\sim 4\,\MSUN$ resolution, \citet{steinwandel_structure_2024} find similar amounts of energy in warm and hot outflows. 

In VESTRAL, we find similar overall qualitative results. In the stacked sample, gas above $10^{4.5}$ K holds $74$ per cent of the tracked energy but only $10$ per cent of the mass, and around the first SN hot gas moves $5 - 10$ times faster than cool gas. These values describe the energy content of gas that started near SN sites, not fluxes through a surface above the disc, so the comparison is qualitative. Moreover, the Lagrangian tracking allows us to address the origin of the cool and warm outflowing gas: around the first SN, all of it is warmed to $\gtrsim10^4$\,K, and an increasing fraction, up to about half, has been through a hot phase and has then cooled (Section~\ref{sec:origins}), consistent with fast radiative cooling near the peak of the cooling curve \citep{Thompson2016, kocjan_2026}.

The gas cells in VESTRAL have a roughly constant mass ($\approx 3\,\MSUN$ at {\tt L16}). They are therefore sub-parsec in the dense clouds where SN blast waves start, but can be much larger at larger distances from the galaxy center, where densities are lower. Fixed-grid wind simulations such as \textsc{CGOLS} \citep{schneider_physical_2020} and \textsc{QUOKKA}/\textsc{QED} \citep{Vijayan2024,He2026} can maintain $\sim 1-10$\,pc cells out to kpc heights, in idealized setups. At this resolution, they better capture thin cooling layers that may be important for mixing between cool and hot phases \citep{hidalgo-pineda_launching_2026}. For example, \citet{He2026} find that this cold-gas growth is suppressed at resolutions worse than $\sim 4$ pc, at least on a fixed Cartesian grid. The two approaches complement each other: VESTRAL follows wind launching in a cosmological ISM, while fixed-grid boxes may better capture outflow physics including small-scale mixing at large distances.

\subsection{Lagrangian baryon cycling and phase transitions} 

Previous studies on the Lagrangian evolution of gas in the baryon cycle include individual SN remnants for $\sim 1$~Myr \citep{kocjan_2026}, gas cycling into and out of the star-forming state in idealised discs \citep{Semenov2017,Semenov2018,Jeffreson2024,KocjanSemenov2026}, or circumgalactic gas over Gyr timescales \citep{Nelson_2013,hafen_2019,hafen_2020,Ramesh2025}. Our tracking over $150$~Myr bridges these time scales, while the high-resolution of VESTRAL simultaneously allows us to bridge from $\sim$\,parsec scales around individual SN and SN clusters, to halo scales. At the level of individual SN explosions and birth-clouds, our analysis shows how dense star-forming clouds ($\nh \gtrsim 10^{3}\,\cc$) are rapidly photoionised and dispersed on few Myr timescales. This is comparable to the $\sim 2 - 9$~Myr cloud and $\mathrm{H_2}$ lifetimes in idealised discs reported by \citet{Semenov2017,Jeffreson2024}. We also noted how gas crosses the $T \sim 10^{4.5 - 5.3}$~K cooling peak within a few Myr, and settles in the $10^{4}$~K photoionised phase rather than cooling directly to cold gas, consistent with the picture of \citet{kocjan_2026}. 

Once gas enters the diffuse $10^{4}$\,K band ($\nh \sim 10^{-4} - 10^{-1}\,\cc$) or the diffuse hot phase ($\nh \lesssim 10^{-3}\,\cc$), our analysis in Fig.~\ref{fig:pooled_flow} shows how a slower evolution, on tens of Myr timescales \citep[see also][]{Ramesh2025}, leads to eventual compression above $\nh \gtrsim 1-10\,\cc$ within colder, star-forming regions \citep{Appel2023}. Future work can separate out the transition rates between distinct gas phases as well as the thermal enthalpy exchange across $(\nh, T)$ space.


\section{CONCLUSIONS AND SUMMARY}
\label{sec:conclusions}

In this study we investigate the Lagrangian thermodynamic and kinematic evolution of interstellar medium (ISM) gas around individual, resolved supernova (SN) explosions during the first billion years ($z \gtrsim 5.5$). To do so, we use the new VESTRAL suite of cosmological hydrodynamical galaxy formation zoom-in simulations spanning $M_{\rm halo} \sim 10^{8 - 10}\,\MSUN$ and $M_\star \sim 10^{5 - 9}\,\MSUN$ at $z=5.5$ \citep{Nelson2027a}. At $3-24\,\MSUN$ baryon mass resolution, these simulations directly follow the formation, evolution, and feedback of individual massive stars, as well as the multiphase structure of the ISM. We use Lagrangian tracer particles to follow the gas around SNe, i.e. initially located within $50$ pc of them. We also take a first look at the impact of SNe on the kinematics and thermodynamics of the gas within $0.25\,\RTWOC$. Our main conclusions are:

\begin{itemize}[leftmargin=2ex, topsep=3pt, itemsep=6pt]
  \item \textbf{Resolved SNe and clustering demographics (Sections~\ref{sec:sn_clustering} and \ref{sec:resolvedSNe}).}
    In total, our sample contains $4\times 9^{5} - 1\times 10^{6}$ resolved individual SNe across nine galaxies. VESTRAL resolves $\sim 87 - 100$~per cent of SNe at {\tt L16} and $ 56 - 75$~per cent at {\tt L15} (Fig.~\ref{fig:SFRadius}). These ranges bracket different measurement methodologies, and apply the standard literature definition that SNe are resolved if their host gas cell diameter is less than a third of their shell-formation radius. For comparison, even under {\textsc{Imladris}'s} strict criterion for resolving the Sedov-Taylor phase ($d_{\rm cell} < 0.1 \,r_{\rm shell}$), the resolved fraction reaches $57 - 71$~per cent at {\tt L16}, and up to $29$~per cent at {\tt L15}. Across our galaxy sample, the first SN in each galaxy explodes at $z_{\rm SN,0} = 8.1 - 17.3$, and $\sim 12$ per cent of all SNe are spatio-temporally clustered. This value depends on whether star formation occurs in single bursts, repeated starbursts, or a settled disc. More than half explode in diffuse gas ($\nh < 1\,\cc$).

  \item \textbf{Rapid ISM heating and multiphase kinematics around the first SN (Sections~\ref{sec:temperatures} and \ref{sec:velocities}).}
    Around the very first SN in each galaxy, blast waves generate hot gas ($T > 10^{4.5}$ K) where none existed previously. This hot phase can reach $T \sim 10^{7-8}$\,K as successive clustered SNe occur, but only comprises $0.1 - 2$ per cent of the gas mass initially within $50$\,pc of the SNe. The vast majority of gas remains cool, below $10^{4.5}$\,K. Kinematically, hot gas rapidly accelerates to $90^{\rm th}$-percentile radial speeds of several $100\,\mathrm{km\,s^{-1}}$ (frequently exceeding $v_{\rm 200c}$), whereas cool gas moves $5 - 10\times$ slower and develops only a modest high-velocity tail ($v_{\rm rad} > 100\,\mathrm{km\,s^{-1}}$) after $\gtrsim 10$ Myr.

  \item \textbf{Thermal history of the cool and warm outflowing gas (Section~\ref{sec:origins}).}
    In $(v_{\rm rad}, c_{\rm s})$ space, the energy budget during active expansion is dominated by high Bernoulli velocity hot gas ($T > 10^{4.5}$ K), while most mass stays below $10^{4.5}$ K. If we select the fast ($v_{\rm rad} > 50\,\mathrm{km\,s^{-1}}$) cool/warm ($T < 10^{4.5}$ K) outflows, their maximum past peak temperature $T_{\max}$ shows that virtually none stayed cool (below $10^{3.7}$~K). However, $\gtrsim 94$ per cent never heat above $10^{4.5}$~K within the first  $\sim10$~Myr, decreasing to $50-65$ per cent at $40-100$\,Myr. We also identify a gas component that heats to warm-hot temperatures ($T_{\max} \gtrsim 10^{4.5}$~K) and subsequently cools. This makes up $\sim 40$ per cent of the outflowing mass after $\gtrsim 40$~Myr (a lower limit). The entropy evolution of this cool/warm gas confirms that it cools non adiabatically, and its cooling times show that radiative cooling is fast enough to account for this. Hot $T > 10^{6}$\,K gas remains radiatively inefficient in most galaxies.
 
  \item \textbf{The gas around SNe in an evolved ISM (Section~\ref{sec:phasespace_flow}).}
    Studying the Lagrangian evolution of gas over $150$~Myr after stacked SN explosions, we find that warm ($2000 < T < 10^{4.5}$~K) and cool ($T < 2000$~K) gas hold $\sim 74$ and $16$ per cent of the tracked mass ($\sim 24$ and $2$ per cent of the energy), whereas hot gas ($T > 10^{4.5}$~K) holds $\sim 10$ per cent of the mass but $74$ per cent of the total energy.\footnote{However, because the hot gas moves much faster than cooler phases, it can still contribute a large fraction to the mass outflow rate, particularly in more massive galaxies \citep{Smith2027}.} Cooling hot gas settles in the diffuse $10^{4}$~K photoionised phase and cools below $2000$~K only after compression to $\nh \gtrsim 1 - 10\,\cc$.
    
  \item \textbf{A first look at the galaxy-wide response (Section~\ref{sec:galaxy_wide}).}
    Within $0.25\,\RTWOC$, the local velocity dispersion, measured relative to the bulk flow, increases with temperature. Characteristically, it is $\lesssim 5 \,\mathrm{km\,s^{-1}}$ in cold gas, $\sim 10 \,\mathrm{km\,s^{-1}}$ in warm gas, and $30 - 150\,\mathrm{km\,s^{-1}}$ in hot gas. However, the quantitative values are complicated by the different spatial scales associated with each phase, and the difficulty of decomposing gas flows into large-scale versus small-scale motions. During SN bursts, the bulk velocity dispersion of the hot gas reaches $150 - 450\,\mathrm{km\,s^{-1}}$. These dynamics are correlated in time with SNe. Across our sample, cold-gas velocity dispersion peaks before SN bursts (median lag $-8$~Myr), warm-gas velocity dispersion tracks it at zero lag, and hot-gas velocity dispersion peaks $\sim 10$~Myr after.
\end{itemize}

Together, these results show that, already in the first billion years, SNe shape both the thermal state and the motions of the ISM around them: individual SNe heat only a small fraction of the surrounding gas, yet this hot gas carries most of its energy and its fastest motions, and drives the gas around SNe through phase cycles lasting from a few to tens of Myr. In particular, the warm, $\sim10^4$\,K gas probed by rest-frame optical emission lines at high redshift holds most of the mass around SNe but only a minor fraction of their energy, and its velocity dispersion responds to SN bursts almost instantaneously: observations of ionized gas thus trace when SNe act, but miss most of the energy they inject, which resides in hot gas. How this picture changes where SNe explode within dense stellar systems, from star clusters (\textcolor{blue}{Nelson et al. in prep}) to nuclear star clusters (\textcolor{blue}{Pillepich et al. in prep}), remains to be explored. Following the gas around SNe out to halo scales will quantify fountain flows, recycling and the enrichment of the intergalactic medium (\textcolor{blue}{Kapahtia et al. in prep}), while extending our first look at the galaxy-wide response across galaxy masses and into observables will show how this local picture shapes the outflows \citep{Smith2027}, the velocity dispersions, the bursty star formation and the episodic gaseous discs \citep{Anirudh2027_disc} of the earliest galaxies, including those observed with JWST. Future work will also assess the relative roles of SN and AGN feedback, gravitational instabilities, gas accretion and mergers in driving the gas motions of high-redshift galaxies.

\section*{Acknowledgments}
BS acknowledges many useful discussions with Eric Rohr, Joey Braspenning and Dimitris Chatzigiannakis. BS, AP, and RA acknowledge funding from the European Union (ERC, COSMIC-KEY, 101087822, PI: Pillepich). DN acknowledges funding from the Deutsche Forschungsgemeinschaft (DFG) through an Emmy Noether Research Group (grant number NE 2441/1-1). This work is supported by the Deutsche Forschungsgemeinschaft (DFG, German Research Foundation) under Germany's Excellence Strategy EXC 2181/1 - 390900948 (the Heidelberg STRUCTURES Excellence Cluster). The simulations have been run as part of the CosmoGASSISM project on the HoreKa and HoreKa 2 supercomputers at the National High-Performance Computing Center NHR@KIT, funded by the Ministry of Science, Research and the Arts Baden-Württemberg, by the Federal Ministry of Education and Research, and the state governments participating in the National High-Performance Computing (NHR) joint funding program (Project ID p0024779, PIs: Nelson/Smith). The authors acknowledge support by the High Performance and Cloud Computing Group at the Zentrum für Datenverarbeitung of the University of Tübingen, the state of Baden-Württemberg through bwHPC and the German Research Foundation (DFG) for funding under Project number 455787709 (bwForCluster BinAC 2). Analysis has used the Vera cluster of the Max Planck Institute for Astronomy (MPIA), as well as the Raven and Viper clusters, operated by the Max Planck Computational Data Facility (MPCDF). All the analysis and visualization in this paper have been performed using the \textsc{Python} and \textsc{C++} programming languages, including the \textsc{NumPy}, \textsc{SciPy}, \textsc{Matplotlib}, \textsc{Astropy}, and \textsc{CORTEX} (COmputational RouTines for EXtreme scale science; \textcolor{blue}{(Saha, Anirudh, Pillepich et al in prep.)} packages. BS and AP acknowledge the use of AI tools (Grammarly, Mistral and Claude) to assist with grammar, phrasing, and consistency checks. All text was edited by the first four authors, and all scientific statements were verified by all authors, who take full responsibility for the content.

\section*{Data Availability}
Data related to this publication is available on request from the corresponding author. The simulations themselves will be publicly released in the future, with data access similar to the IllustrisTNG release \citep{Nelson_2019}.

\bibliographystyle{mnras}
\bibliography{references}


\appendix

\section{ISM response across the sample}
\label{app:sample}

\begin{figure*}
  \centering
  \includegraphics[width=0.45\textwidth]{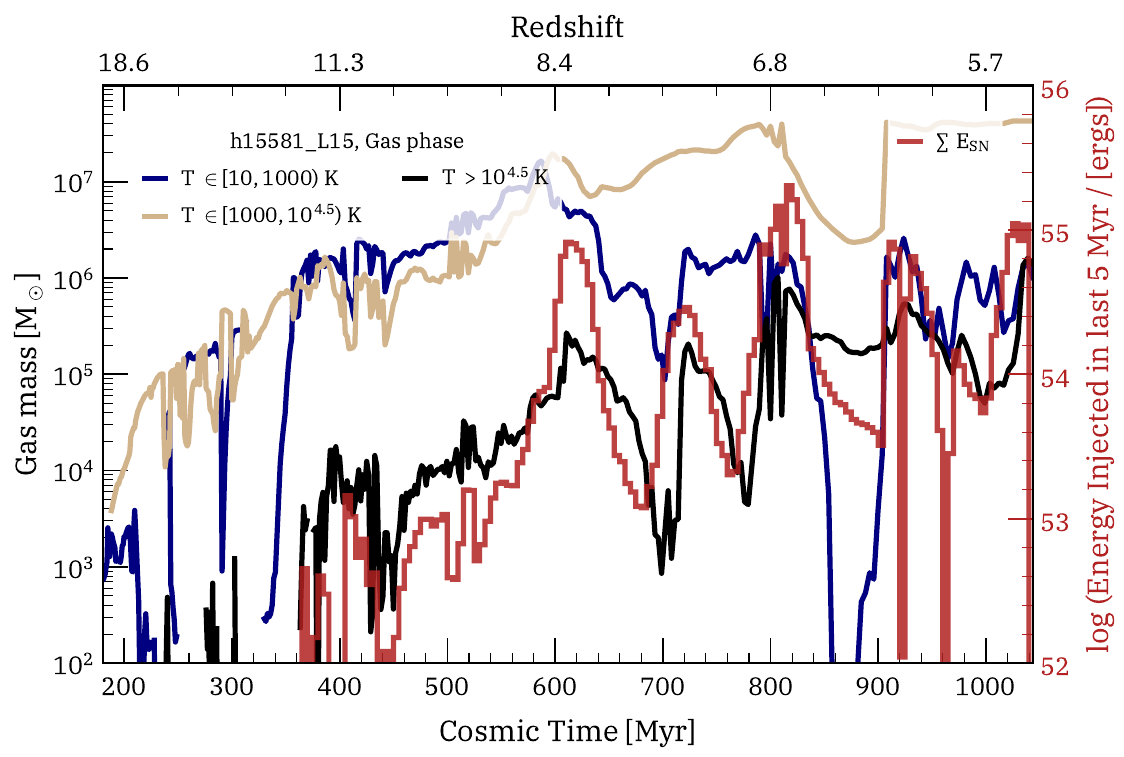}
  \includegraphics[width=0.45\textwidth]{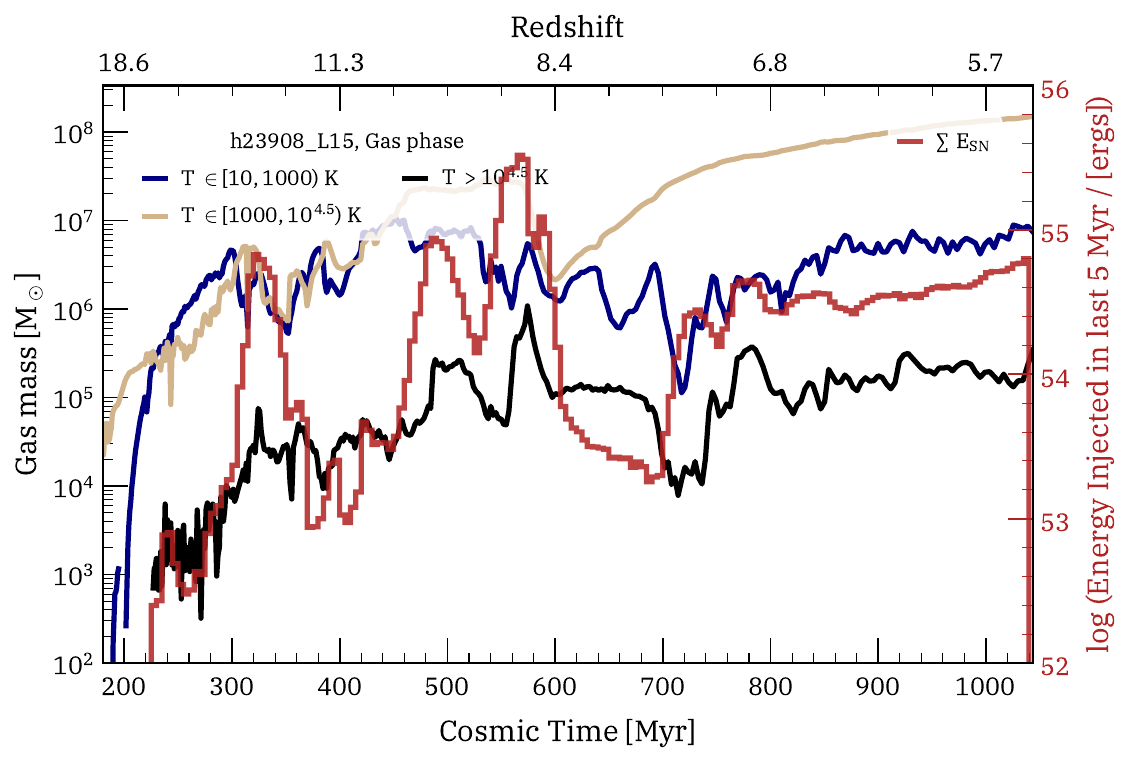}
  \includegraphics[width=0.45\textwidth]{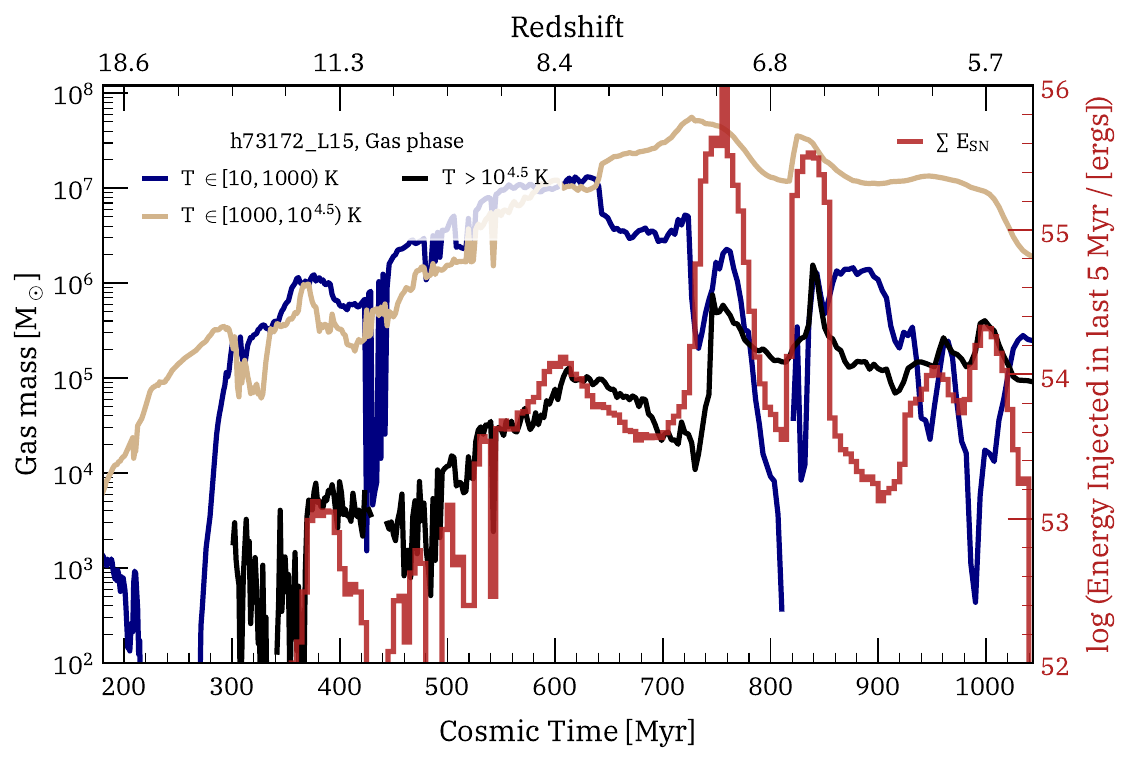}
  \includegraphics[width=0.45\textwidth]{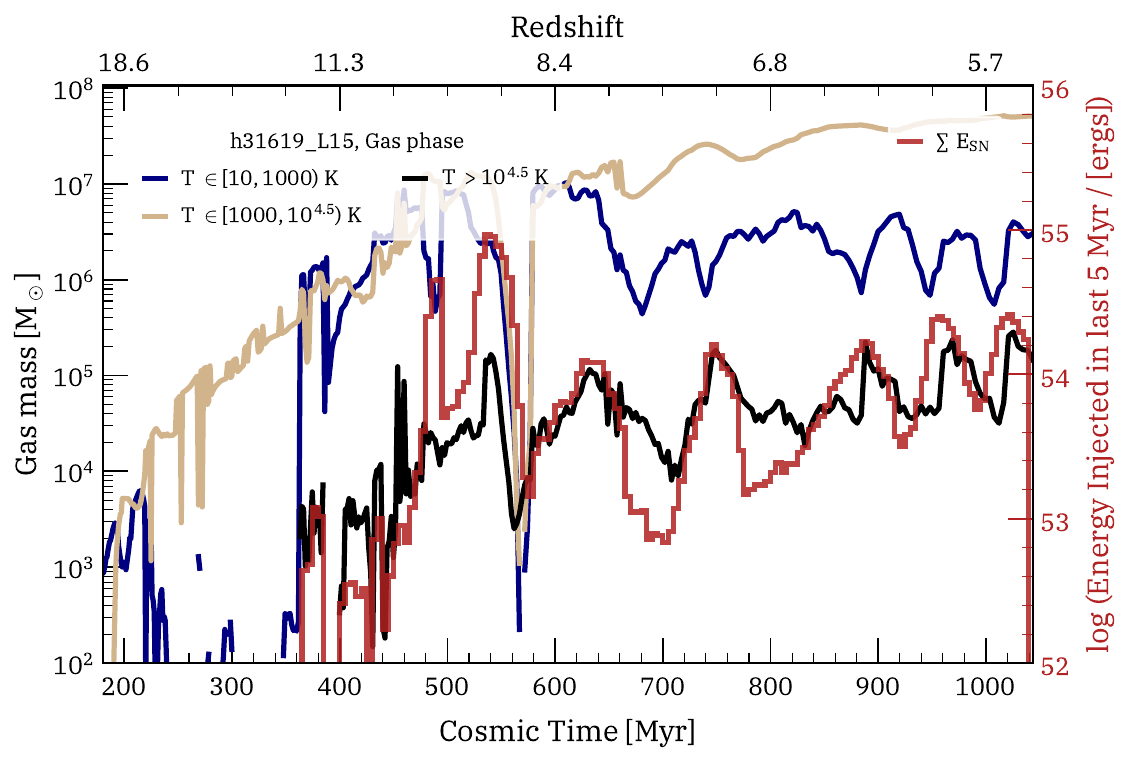}
  \includegraphics[width=0.45\textwidth]{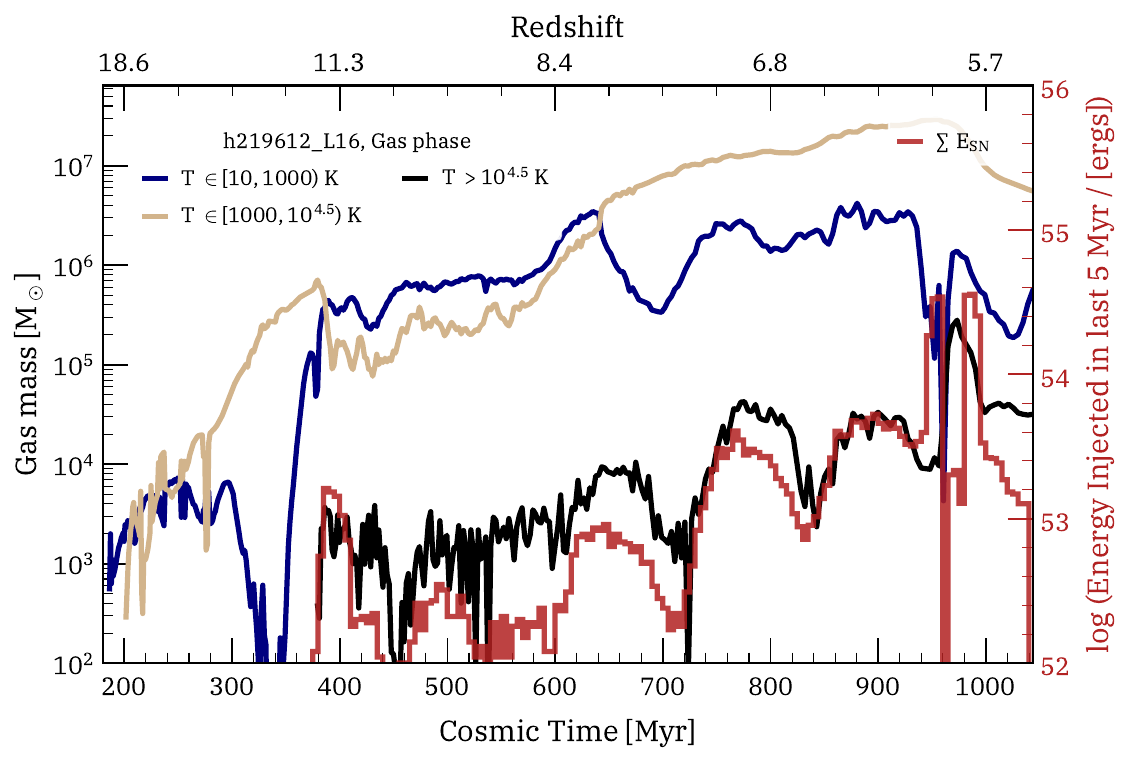}
  \includegraphics[width=0.45\textwidth]{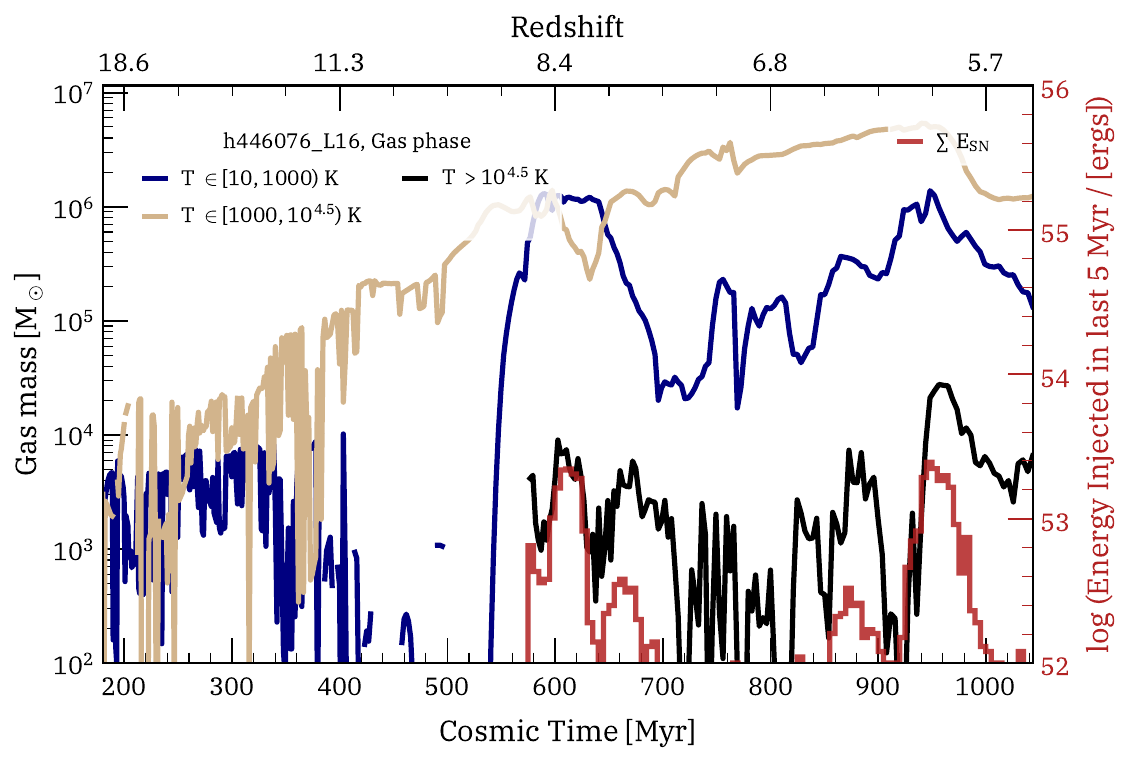}
  \includegraphics[width=0.45\textwidth]{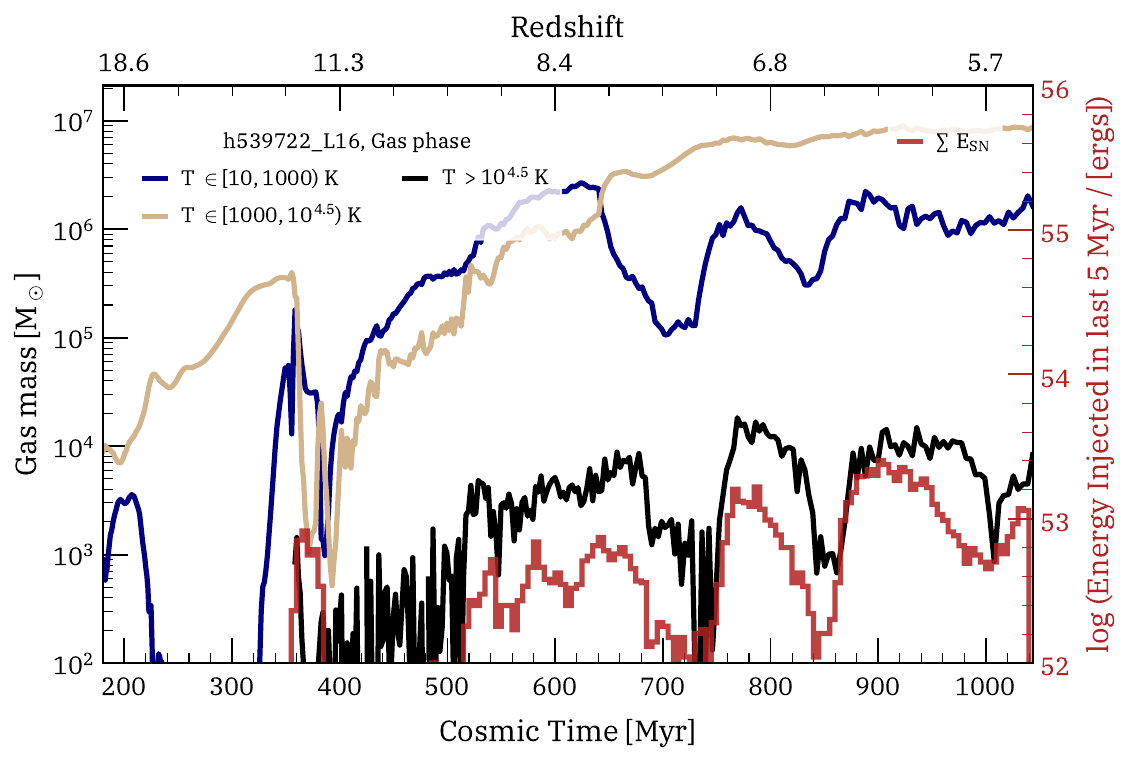}
  \includegraphics[width=0.45\textwidth]{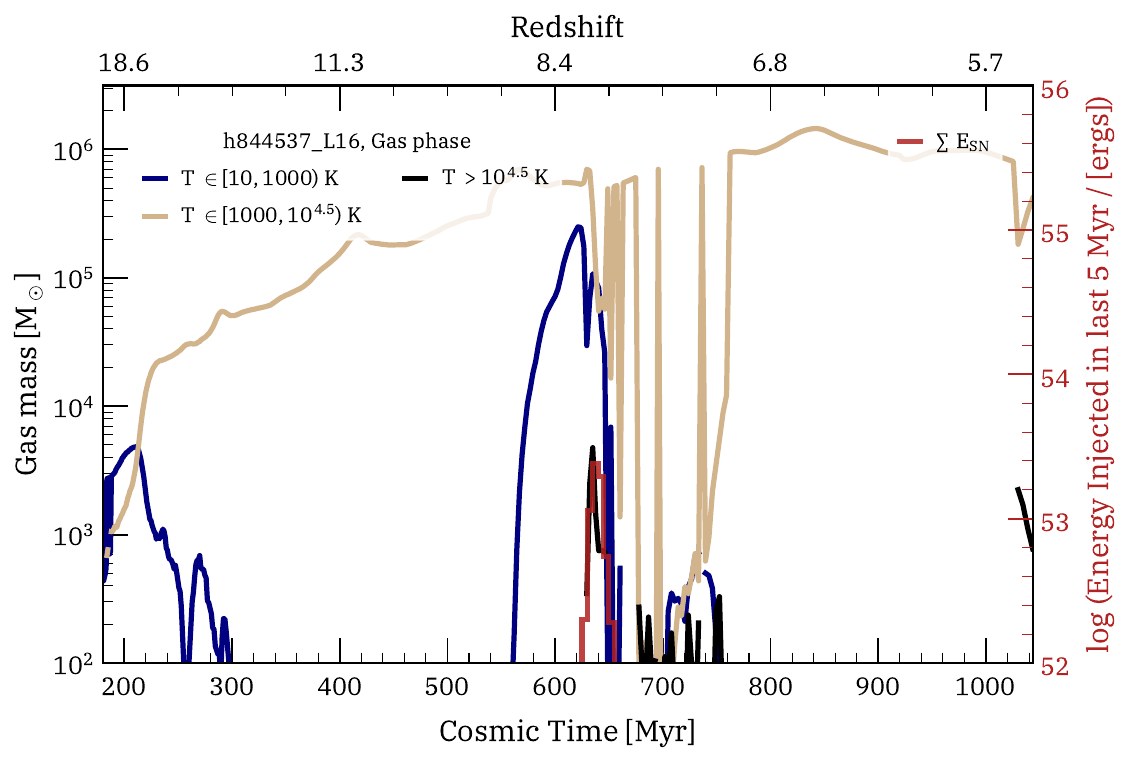}
  \caption{Galaxy-wide multiphase kinematic and mass response to SN feedback. As in Figure \ref{fig:gal_vel_phases}, but showing additional galaxies from the VESTRAL suite. In particular, it plots the time evolution of the gas mass in different phases, and its relationship to the 5\,Myr averaged supernova energy injection rate (red; see text).}
  \label{fig:gal_temp_collage}
\end{figure*}

Figure \ref{fig:gal_temp_collage} repeats the analysis of Figure \ref{fig:gal_vel_phases} (lower panel), except for additional galaxies in our sample. In particular, it shows the gas mass within $0.25\,\RTWOC$ in the cold (dark blue), warm (tan), and hot (black) phases (left $y$-axis) compared against $\sum E_{\rm SN}$ (right $y$-axis). Periods of abundant cold gas are rapidly followed by star formation and significant supernova energy injection, that depletes the cold phase while forming the hot phase.

\label{lastpage}
\end{document}